\documentclass[aps,pra,notitlepage,superscriptaddress,onecolumn]{revtex4-2}

\usepackage{amsmath, amssymb}
\usepackage{graphicx}	
\usepackage{bm} 
\usepackage{color}
\usepackage{hyperref}
\usepackage[version=4]{mhchem}
\usepackage{physics}
\usepackage{float}
\usepackage{xspace}

\newcommand{\mrm}[1]{\mathrm{#1}}
\newcommand{\mcal}[1]{\mathcal{#1}}

\newcommand{\blk}{{\texttt{block2}}}
\newcommand{\getrandommps}[1]{%
  \texttt{DMRGDriver.\allowbreak get\_\allowbreak random\_\allowbreak mps(#1)}}

\newcommand{\peroxo}{peroxo-\ce{[Cu2O2]^{2+}}\xspace}
\newcommand{\bisoxo}{bis($\mu$-oxo)-\ce{[Cu2O2]^{2+}}\xspace}

\newcommand{\papertitle}{QSCI-Seeded DMRG: Initializing Density Matrix Renormalization Group Calculations with Quantum-Selected Configuration Interaction Wave Functions}

\begin{document}

\title{\papertitle}

\author{Yuya O. Nakagawa}
\email{nakagawa@qunasys.com}
\author{Soichiro Nishio}
\affiliation{QunaSys Inc., Aqua Hakusan Building 9F, 1-13-7 Hakusan, Bunkyo, Tokyo 113-0001, Japan}

\author{Wataru Mizukami}
\affiliation{ Center for Quantum Information and Quantum Biology,
  The University of Osaka, 1-2 Machikaneyama, Toyonaka 560-8531, Japan}
\affiliation{QunaSys Inc., Aqua Hakusan Building 9F, 1-13-7 Hakusan, Bunkyo, Tokyo 113-0001, Japan}

\date{\today}
\begin{abstract} 
Quantum-selected configuration interaction (QSCI) is a promising method for applying noisy intermediate-scale quantum and early fault-tolerant quantum computing devices to quantum chemistry, but its accuracy on near-term hardware is often limited by noise, finite sampling, and the lack of clear guidelines for choosing effective input states.
In this study, we propose \textit{QSCI-seeded DMRG}, which uses a superposition of a random matrix product state and the QSCI wave function as the initial state of the density matrix renormalization group (DMRG), a powerful classical method for quantum chemistry.
We evaluate the proposed method for polycyclic aromatic hydrocarbons and transition-metal complexes with 20 to 34 spatial orbitals, using classical selected configuration interaction wave functions and QSCI wave functions with classically simulated sampling.
We show that the proposed method can improve convergence by avoiding spin contamination, which can occur with random initial states, and can also achieve slightly lower variational energies than with an initial state based only on orbital occupation numbers.
We also demonstrate a workflow that applies $N$-electron valence state second-order perturbation theory to QSCI-seeded DMRG.
Our results suggest a promising quantum--classical hybrid strategy that combines near-term quantum devices with established classical methods such as DMRG and subsequent perturbation theory.
\end{abstract}

\maketitle 

\section{Introduction}
\label{sec:introduction}
Quantum computing technologies have advanced substantially over the past decade, and their use is being actively explored not only in academia but also in industry.
In particular, the number of qubits in noisy intermediate-scale quantum (NISQ) devices~\cite{Preskill2018nisq} has grown from a few~\cite{Barends2014surface,Kelly2015repetition} to more than a hundred in the last ten years, and the error rates of quantum operations have decreased to the order of 0.1\%~\cite{Kim2023utility,Moses2023h2,Evered2023gates}.
Furthermore, many prototype demonstrations of quantum error correction, which is indispensable for large-scale quantum computation~\cite{Nielsen2010qcqi}, have recently been reported.
The break-even regime, in which error correction makes the error rate of logical qubits lower than that of physical qubits, is reportedly within reach, and the path toward fault-tolerant quantum computing (FTQC) is steadily taking shape~\cite{GoogleQuantumAI2023surface,GoogleQuantumAI2025below,Sivak2023breakeven,Ni2023breakeven,Bluvstein2024logical,Paetznick2024logical}.

Quantum chemistry calculations are of great academic and industrial importance and are regarded as one of the most promising applications of quantum computing~\cite{Cao2019review,McArdle2020review,Bauer2020review}.
Quantum-selected configuration interaction (QSCI)~\cite{Kanno2026qsci} has attracted attention as one of the key methods for performing such calculations in the NISQ regime and the forthcoming early stage of FTQC (early-FTQC)~\cite{Campbell2022hubbard,Lin2022heisenberg,Suzuki2022qem,Ding2023phase,Akahoshi2024star,Katabarwa2024early,Kshirsagar2024robust,Kuroiwa2025preftqc}.
In these regimes, the numbers of physical and logical qubits and the gate fidelities available for computation are limited, which makes it difficult to execute ``full'' quantum algorithms, such as quantum phase estimation~\cite{Kitaev1995qpe,Cleve1998qpe}, in which the quantum computer outputs the final computational result, e.g., the energies of molecules~\cite{Abrams1999qpe,AspuruGuzik2005qpe,Reiher2017femoco}.
In contrast, QSCI uses the quantum computer only to select the electron configurations (basis states of the Hilbert space) needed to describe the electronic state of the target molecule, while the energy is computed by the conventional selected configuration interaction (CI) method~\cite{Huron1973cipsi,Holmes2016hci,Tubman2020asci}.
That is, the Hamiltonian is diagonalized in the selected subspace on a classical computer.
Concretely, the electron configurations are selected by measuring the so-called input quantum state of QSCI prepared on the quantum computer, which may be hard to reproduce on classical computers but must contain, with large weights, the configurations important for the problem.
Because the final output energy is computed on a classical computer, QSCI avoids the direct effect of noise on the energy.
At the same time, classically simulating the sampling of electron configurations by the quantum computer is expected to be hard under some assumptions~\cite{Arute2019supremacy}, so that QSCI may achieve accurate calculations with a potential quantum advantage.

However, when QSCI is performed on currently available quantum hardware, the accuracy of the resulting energy is typically insufficient, because of the still excessive noise on such hardware, the limited number of measurements for selecting electron configurations, and, more fundamentally, the nontrivial question of which quantum state should be prepared as the input state of QSCI.
One approach to this problem is to exploit the results of QSCI in accurate classical computational methods. A prominent example is the hardware experiment of QSCI with up to 77 qubits, reported under the name sample-based quantum diagonalization (SQD)~\cite{RobledoMoreno2025sqd} about one year and three months after QSCI was proposed (based on the dates of the first arXiv preprints).
In that work, a technique called configuration recovery, which corrects and processes the configurations selected by the quantum computer and repeats the subspace diagonalization, was adopted. This technique substantially improved the accuracy of the QSCI results and triggered a wide variety of applications of QSCI to quantum chemistry calculations.
Other proposed methods include the use of the QSCI wave function as a trial wave function of quantum--classical hybrid auxiliary-field quantum Monte Carlo (QC-AFQMC)~\cite{Huggins2022qcafqmc}, called QC-QSCI-AFQMC~\cite{Yoshida2025qsciafqmc,Danilov2025afqmcsqd}, and quantum-selected heat-bath CI~\cite{Graves2026qshci}, which uses the results of QSCI in the criterion for selecting configurations in heat-bath CI~\cite{Holmes2016hci}.

In this study, as a way to exploit QSCI for accurate and widely applicable theoretical analysis of quantum chemical systems, we propose incorporating the results of QSCI into the initial state of the density matrix renormalization group (DMRG)~\cite{White1992dmrg,White1993dmrg,White1999qcdmrg,Chan2002dmrg}, a representative high-accuracy method on classical computers.
DMRG is a numerical method for computing eigenstates of Hamiltonians of quantum many-body systems and has long been used in condensed matter physics and quantum chemistry~\cite{Schollwock2005review,Schollwock2011mps,Chan2011review,Wouters2014review,Olivares2015practice,Baiardi2020review}.
In quantum chemistry, DMRG can compute energies comparable to those of exact methods, such as full CI and complete active space CI (CASCI), even for systems too large for these methods.
It has contributed to elucidating complex electronic structures with so-called multireference character, which are difficult to analyze with methods based on a single reference wave function~\cite{Chan2011review,Wouters2014review,Olivares2015practice,Baiardi2020review}.
It is also known that combining DMRG with perturbative methods allows both static correlation, which DMRG captures well, and dynamic correlation to be incorporated efficiently, and many such computational workflows have been proposed~\cite{Kurashige2011caspt2,Guo2016nevpt2,Yanai2015review}.

Technically, DMRG is a variational method based on quantum states called matrix product states (MPSs)~\cite{Schollwock2011mps}.
It optimizes the tensors that constitute the MPS one by one so as to minimize the energy expectation value, and is designed to converge to the ground state.
Efficient convergence of DMRG to an appropriate ground state, namely a state with lower (variational) energy and the desired symmetry, is therefore crucial for reducing the computational time on classical computers.
Indeed, the convergence of DMRG has been studied extensively since its early days, and it is known to be strongly affected by many factors such as the nature of the target system, the type and ordering of molecular orbitals, the parameter of the MPS called the bond dimension, and the initial state~\cite{Legeza2003order,Moritz2005order,Moritz2006environment,Ma2013natorb,Wouters2014review}.
In this study, we focus on the initial state, an important factor in the convergence, and aim to improve the convergence of DMRG by exploiting the results of QSCI for it.
We refer to this approach as \textit{QSCI-seeded DMRG}.

The rest of the paper is organized as follows.
In Sec.~\ref{sec:method}, we describe the details of the proposed method. In Sec.~\ref{sec:results}, we present the results of numerical calculations examining the performance of QSCI-seeded DMRG.
We discuss several aspects of our numerical results, conclude this study, and present an outlook in Sec.~\ref{sec:summary}.
The Supplementary Information (SI) provides further details of the methods and the examined systems, as well as additional numerical analyses and data.

\section{Method}
\label{sec:method}
In this section, we describe the details of the proposed method.
We first review DMRG and QSCI, and then explain how we construct the initial states for DMRG proposed in this study.
Finally, we describe the settings of the numerical calculations in this study.

We consider the electronic Hamiltonian of a quantum chemical system defined on $N_O$ spatial orbitals,
\begin{equation} \label{eq: def of chem. Ham.}
\hat{H} = E_c
+ \sum_{p,q=1}^{N_O} \sum_{\sigma=\uparrow,\downarrow} h_{pq} \hat{a}_{p,\sigma}^\dagger \hat{a}_{q,\sigma}
+ \frac{1}{2} \sum_{p,q,r,s=1}^{N_O} \sum_{\sigma,\tau=\uparrow,\downarrow} g_{pqrs} \hat{a}_{p,\sigma}^\dagger \hat{a}_{q,\tau}^\dagger \hat{a}_{r,\tau} \hat{a}_{s,\sigma}.
\end{equation}
Here, $E_c$ is a constant term that includes the nuclear repulsion energy, and $h_{pq}$ and $g_{pqrs}$ are the one- and two-electron integrals, respectively.
$\hat{a}_{p,\sigma}^\dagger$ and $\hat{a}_{p,\sigma}$ are the creation and annihilation operators of an electron with spin $\sigma=\uparrow,\downarrow$ in orbital $p$, and they satisfy the anticommutation relations $\{\hat{a}_{p,\sigma}, \hat{a}_{q,\tau}^\dagger\} = \delta_{pq} \delta_{\sigma\tau}$ and $\{\hat{a}_{p,\sigma}, \hat{a}_{q,\tau}\} = \{\hat{a}_{p,\sigma}^\dagger, \hat{a}_{q,\tau}^\dagger\} = 0$.
Our goal is to obtain the ground state of the Hamiltonian $\hat{H}$.
A general electronic state of this system is expanded as
\begin{equation}
\ket{\Psi} = \sum_{s_1,s_2,\ldots,s_{N_O}=0,1,2,3} C_{s_1 s_2 \cdots s_{N_O}} \ket{s_1 s_2 \cdots s_{N_O}},
\end{equation}
with $4^{N_O}$ coefficients $C_{s_1 s_2 \cdots s_{N_O}}$.
Here, $s_i = 0,1,2,3$ denotes the occupation of orbital $i$, corresponding to an empty orbital, a single spin-up electron, a single spin-down electron, and a doubly occupied orbital, respectively, and the state $\ket{s_1 s_2 \cdots s_{N_O}}$ is the direct product of the occupation states $\ket{s_i}$ of the orbitals $i$ (with some fixed ordering of the fermionic operators).

\subsection{Review of DMRG}
\label{subsec:review_dmrg}
DMRG was originally inspired by the renormalization group in condensed matter physics, and it computes the ground states of quantum many-body systems efficiently and accurately by exploiting their entanglement structure~\cite{White1992dmrg,White1993dmrg,Schollwock2005review}.
DMRG has also been widely applied in quantum chemistry~\cite{White1999qcdmrg,Chan2002dmrg,Chan2011review,Wouters2014review,Olivares2015practice,Baiardi2020review}, and it has become an indispensable high-accuracy method for molecular systems with strong electron correlation and multireference character.

Although DMRG was originally formulated without MPSs, it is now usually understood as an algorithm based on MPSs~\cite{Schollwock2011mps}.
In DMRG, we consider the following variational quantum state called an MPS:
\begin{equation} \label{eq: def of MPS}
\ket{\Psi_\mrm{MPS}} = \sum_{s_1,\ldots,s_{N_O}=0,1,2,3} \sum_{\alpha_1=1}^{D_1} \sum_{\alpha_2=1}^{D_2} \cdots \sum_{\alpha_{N_O-1}=1}^{D_{N_O-1}} 
 A^{[1] s_1}_{\alpha_1} A^{[2] s_2}_{\alpha_1\alpha_2} \cdots A^{[N_O-1] s_{N_O-1}}_{\alpha_{N_O-2}\alpha_{N_O-1}} A^{[N_O] s_{N_O}}_{\alpha_{N_O-1}} \ket{s_1 s_2 \cdots s_{N_O}},
\end{equation}
where $A^{[i]s_i}_{\alpha_{i-1}\alpha_i}$ is a three-leg tensor (with three indices $s_i$, $\alpha_{i-1}$, and $\alpha_i$), and the indices $\alpha_{i-1}$ and $\alpha_i$ run over $1,2,\ldots,D_{i-1}$ and $1,2,\ldots,D_i$, respectively (for $i=2,3,\ldots,N_O-1$). The tensors at both ends, $A^{[1] s_1}_{\alpha_1}$ and $A^{[N_O] s_{N_O}}_{\alpha_{N_O-1}}$, are two-leg tensors.
For a fixed electron configuration $s_1, s_2, \ldots, s_{N_O}$, the coefficient $C_{s_1 s_2 \cdots s_{N_O}}$ of the MPS is given by the product of matrices $A^{[1] s_1}A^{[2] s_2} \cdots A^{[N_O] s_{N_O}}$, hence the name matrix product state.
We call $D = \max_i D_i$ the bond dimension of the MPS.

The basic algorithm of DMRG optimizes the tensors $A^{[i]}$ constituting the MPS [Eq.~\eqref{eq: def of MPS}] locally one by one so as to minimize the total energy expectation value $\ev{\hat{H}}{\Psi_\mrm{MPS}}$.
Optimizing the tensors in order from $i=1$ to $N_O$ is called a half sweep, and optimizing them in reverse order from $N_O$ to $1$ is the other half sweep; the two half sweeps together are called a sweep.
DMRG usually repeats sweeps until the total energy expectation value converges.
Whether the optimization proceeds effectively and how quickly it converges are crucial for the success of DMRG.
It is known that DMRG can sometimes be trapped in local minima and fail to reach the desired electronic state or a sufficiently low energy.
Various remedies for this problem have been studied, and this study focuses on one of them: the effect of the choice of the initial state (initial MPS) of DMRG on the accuracy and convergence speed.

\subsection{Review of QSCI}
\label{subsec:review_qsci}
QSCI is an important idea for utilizing NISQ and early-FTQC devices for quantum chemistry calculations~\cite{Kanno2026qsci}.
In QSCI, one first prepares an input state $\ket{\Phi}$ on a quantum computer and measures it to obtain a set of $R$ electron configurations, $\mcal{C} = \left\{ \ket{d_1^{(1)} d_2^{(1)} \cdots d_{N_O}^{(1)}}, \ket{d_1^{(2)} d_2^{(2)} \cdots d_{N_O}^{(2)} }, \ldots, \ket{d_1^{(R)} d_2^{(R)} \cdots d_{N_O}^{(R)}} \right\}$, where $d_i^{(j)}=0,1,2,3$ denotes the occupation of orbital $i$ in the $j$th configuration.
Specifically, when the input state $\ket{\Phi}$ is expanded as
\begin{equation}
  \ket{\Phi} = \sum_{s_1, s_2, \ldots, s_{N_O}} C^{\Phi}_{s_1 s_2 \cdots s_{N_O}} \ket{s_1 s_2 \cdots s_{N_O}},
\end{equation}
a projective measurement onto the occupation-number eigenstates $\{ \ket{s_1 s_2 \cdots s_{N_O}} \}_{s_1, s_2, \ldots, s_{N_O}=0,1,2,3}$ yields each state $\ket{s_1 s_2 \cdots s_{N_O}}$ with probability $|C^{\Phi}_{s_1 s_2 \cdots s_{N_O}}|^2$.
In the simplest approach, the measurement is repeated $N_\mrm{shots}$ times, and the $R$ most frequently observed configurations are adopted as $\mcal{C}$.

Next, the Hamiltonian~\eqref{eq: def of chem. Ham.} is projected onto the subspace $\mrm{span}\,\mcal{C}$ spanned by the obtained configurations:
\begin{equation}
\hat{H}_\mcal{C} = \hat{P}_{\mcal{C}} \hat{H} \hat{P}_{\mcal{C}}, \quad \hat{P}_{\mcal{C}} = \sum_{\ket{d} \in \mcal{C}} \ket{d}\bra{d}.
\end{equation}
Here, $\hat{H}_\mcal{C}$ is the Hamiltonian projected onto the subspace $\mrm{span}\,\mcal{C}$ (an $R\times R$ matrix), and $\hat{P}_{\mcal{C}}$ is the corresponding projection operator.
Diagonalizing the projected Hamiltonian $\hat{H}_\mcal{C}$ on a classical computer gives the approximate ground state $\ket{\psi_\mrm{QSCI}}$ and the approximate ground-state energy $E_\mrm{QSCI}$ of QSCI. This is the basic procedure of QSCI.
In the numerical calculations presented in the next section, we also use the results of classical selected CI (cSCI), in which the set of configurations $\mcal{C}$ is selected by an existing method on a classical computer and the projected Hamiltonian is diagonalized in the same way.
In this paper, we sometimes refer to QSCI and cSCI collectively as SCI.

One of the most important factors that determine the accuracy of QSCI is the choice of the input state $\ket{\Phi}$.
Ideally, $\ket{\Phi}$ should be as close as possible to the true ground state.
In that case, the configurations with large weights in the true ground state, that is, the important configurations, are likely to be included in the set $\mcal{C}$ obtained by measuring $\ket{\Phi}$.
As a result, the QSCI result is also expected to approximate the true ground state well.
There are various proposals for how the input state of QSCI should be prepared, such as a state obtained by a loosely converged variational quantum eigensolver~\cite{Peruzzo2014vqe,Kanno2026qsci}, the unitary cluster Jastrow ansatz~\cite{Matsuzawa2020ucj,Motta2023lucj}, an adaptively constructed ansatz~\cite{Nakagawa2024adaptqsci}, and a time-evolved state under the target Hamiltonian~\cite{Sugisaki2025hsbqsci,Mikkelsen2025teqsci,Yu2025skqd}.
It should be noted that, when the exact ground state is used as the input state of QSCI, configurations that are important but have relatively small weights are obtained only after an enormous number of measurements, so that the accuracy of QSCI in a practical number of measurements may not be satisfactory~\cite{Reinholdt2025critical}.

\subsection{Proposed method}
In this study, we propose QSCI-seeded DMRG, which exploits the wave function $\ket{\psi_\mrm{QSCI}}$ obtained by QSCI for the initial state of DMRG.
In this subsection, we describe the details of the proposed method by first reviewing the conventional random MPS initial states, which are examined in the numerical calculations for comparison, and then introducing our proposed initial state based on the SCI wave function.

\subsubsection{Two random MPSs}
The simplest initial state of DMRG is a random MPS with bond dimension $D$, $\ket{\mrm{randMPS}_D}$.
Specifically, each element of the tensors $A^{[i]s_i}_{\alpha_{i-1}\alpha_i}$ of the MPS [Eq.~\eqref{eq: def of MPS}] is initialized randomly.
An important point here is that the MPS tensors have a block structure when the wave function has symmetries.
In this study, we consider MPSs that respect the symmetries of the total electron number $N_\mrm{e}$ and the $z$ component of the total spin, $S_z$.
That is, we consider only wave functions $\ket{\Psi}$ that are eigenstates with specific quantum numbers of $N_\mrm{e}$ and $S_z$.
In this case, the quantum numbers $N_\mrm{e}^{(i)}(\alpha_i)$ and $S_z^{(i)}(\alpha_i)$ can be assigned to the leg $\alpha_i$ of the MPS tensors (physically, they correspond to the quantum numbers of the Schmidt vectors of the subsystem consisting of the orbitals $1,\ldots,i$).
Then the tensor $A^{[i]s_i}_{\alpha_{i-1}\alpha_i}$ has a block structure in which only the combinations of indices satisfying the conservation laws $N_\mrm{e}^{(i)}(s_i) + N_\mrm{e}^{(i-1)}(\alpha_{i-1}) = N_\mrm{e}^{(i)}(\alpha_i)$ and $S_z^{(i)}(s_i) + S_z^{(i-1)}(\alpha_{i-1}) = S_z^{(i)}(\alpha_i)$ are nonzero, where $N_\mrm{e}^{(i)}(s_i)$ and $S_z^{(i)}(s_i)$ are the quantum numbers corresponding to the occupation $s_i$ of orbital $i$.
Therefore, in the random initialization, only the elements that are nonzero under this block structure need to be initialized randomly.
One must decide which quantum numbers $N_\mrm{e}^{(i)}(\alpha_i)$ and $S_z^{(i)}(\alpha_i)$ are assigned to the $D_i$ values of the leg $\alpha_i =1,\ldots,D_i$, which we call the \textit{initial distribution over symmetry sectors}.
It has been reported that symmetry sectors lost in the early stage of the optimization may not be recovered in the subsequent sweeps~\cite{Chan2004algorithm}, which suggests that the initial distribution may need to be chosen carefully.
In this study, for the random MPS, we used an initial distribution over symmetry sectors that is determined only by the system size (the number of orbitals) and the quantum numbers $(N_\mrm{e}, S_z)$ of the target state (the details are given in Sec.~\ref{sec:si_random_mps} of the SI).
The random MPS based on this distribution is generated by the function \getrandommps{...} of the numerical DMRG package \blk~\cite{Zhai2023block2}.

Alternatively, some information about the target ground state can be reflected in the initial distribution over symmetry sectors.
\blk{} also provides an option, \getrandommps{..., occs=...}, that determines the initial distribution over symmetry sectors from the orbital occupation numbers (\texttt{occs}), i.e., the expectation values of the occupation-number operators of the orbitals $n_i = \ev{\hat{n}_i} = \ev{\hat{a}_{i,\uparrow}^\dagger \hat{a}_{i,\uparrow} + \hat{a}_{i,\downarrow}^\dagger \hat{a}_{i,\downarrow}}$ for $i=1,\ldots,N_O$, calculated by some (typically less costly) method.
In the following, we call the random initial state constructed from the orbital occupation numbers $n_i^\mrm{SCI} = \ev{\hat{n}_i}{\psi_\mrm{SCI}}$ of an SCI wave function ($\ket{\psi_\mrm{SCI}} =\ket{\psi_\mrm{QSCI}}$ or $\ket{\psi_\mrm{cSCI}}$) the \textit{occupation-informed random MPS} and denote it by $\ket{\mrm{occ}_D(\psi_\mrm{SCI})}$ (the details of the construction are given in Sec.~\ref{sec:si_random_mps} of the SI).
When it is clear from which state the occupation numbers are taken, we also write it as $\ket{\mrm{occ}_D}$.
As introduced in the \blk{} tutorial~(\url{https://block2.readthedocs.io/en/latest/user/advanced.html#initial-guess-with-occupation-numbers}, accessed 16 November 2026), $\ket{\mrm{occ}_D}$ can accelerate the convergence of DMRG; however, it sometimes reaches a higher (variational) energy than the usual random MPS.
We note that, although $\ket{\mrm{occ}_D}$ uses information from $\ket{\psi_\mrm{SCI}}$, it is not the wave function itself. It only reflects the occupation numbers of the orbitals.

\subsubsection{Proposed initial state}
Since the SCI wave function $\ket{\psi_\mrm{SCI}}$ is expected to be close to the true ground state, partially incorporating it into the initial MPS of DMRG may improve the convergence and accuracy of DMRG.
We therefore propose the following superposition of a random MPS and the SCI wave function as the initial state (MPS) of DMRG:
\begin{equation} \label{eq: proposed state in naive form}
\ket{\tilde{\Psi}_{D}^{\eta}(\psi_\mrm{SCI})} \propto \sqrt{1-\eta}\ket{\mrm{randMPS}_D} + \sqrt{\eta} \ket{\psi_\mrm{SCI}}.
\end{equation}
Here, $\eta$ is a parameter that controls the ratio of the contributions of the random MPS and the SCI wave function and satisfies $0 \leq \eta \leq 1$. The initial state is a pure random MPS for $\eta = 0$ and the SCI wave function itself for $\eta = 1$.
Since $\ket{\mrm{randMPS}_D}$ and $\ket{\psi_\mrm{SCI}}$ are not orthogonal in general, the state must be normalized appropriately.
Unlike $\ket{\mrm{occ}_D}$, the proposed state $\ket{\tilde{\Psi}_{D}^{\eta}(\psi_\mrm{SCI})}$ partially incorporates the SCI wave function itself while retaining a certain amount of randomness controlled by the parameter $\eta$, which may improve the convergence of DMRG.
In this study, we mostly used the heuristically chosen value $\eta = 0.2$ and, for comparison, $\eta = 1$, which corresponds to the SCI wave function itself.
The choice of $\eta$ is discussed in Sec.~\ref{sec:results} and Sec.~\ref{sec:si_eta} of the SI.

The state~\eqref{eq: proposed state in naive form} itself is not an MPS with bond dimension $D$, so we need to construct an approximate MPS of the proposed initial state in the following manner to use it as the initial state of DMRG.
First, the SCI wave function $\ket{\psi_\mrm{SCI}}$ is compressed into an MPS $\ket{\psi_\mrm{SCI}^{D}}$ with bond dimension $D$. This follows the standard construction of a canonical MPS: singular value decompositions are performed sequentially from orbital $i=1$, and the bond dimension is truncated to $D$ (see also Ref.~\cite{Li2021ctns} for a related procedure).
Next, by taking the direct sum of the MPSs representing the random MPS $\ket{\mrm{randMPS}_D}$ and the compressed SCI wave function $\ket{\psi_\mrm{SCI}^{D}}$, we obtain an MPS with bond dimension $2D$ that exactly represents $\sqrt{1-\eta}\ket{\mrm{randMPS}_D} + \sqrt{\eta} \ket{\psi_\mrm{SCI}^{D}}$.
Finally, this state is compressed again to bond dimension $D$ following the standard construction of a canonical MPS, which yields the final initial MPS $\ket{\Psi_{D}^{\eta}(\psi_\mrm{SCI})}$ with bond dimension $D$.
We symbolically denote this proposed state as
\begin{equation} \label{eq: proposed state in compressed form}
\ket{\Psi_{D}^{\eta}(\psi_\mrm{SCI})} = \mrm{Compress}_D \left( \sqrt{1-\eta}\ket{\mrm{randMPS}_D} + \sqrt{\eta} \ket{\psi_\mrm{SCI}^{D}} \right),
\end{equation}
where $\mrm{Compress}_D(\cdot)$ denotes the compression of an MPS to bond dimension $D$.
When the reference SCI wave function is clear, we also abbreviate it as $\ket{\Psi_D^{\eta}}$.
Specifically, QSCI-seeded DMRG denotes DMRG started from $\ket{\Psi_D^{\eta}(\psi_\mrm{QSCI})}$.
The same construction with $\ket{\psi_\mrm{cSCI}}$ is also examined in Sec.~\ref{sec:results} as a benchmark.

We comment on previous studies on the initialization of DMRG, in particular those that utilized information from Slater determinants or CI calculations.
In early quantum-chemical DMRG studies, the states of the environment block in the warm-up procedure (the first half sweep), which effectively determine the initial MPS, were guessed from low-energy Slater determinants~\cite{Chan2002dmrg}, and it was shown that the converged energy and the rate of convergence depend significantly on how these environment states are constructed~\cite{Moritz2006environment}.
In the dynamically extended active space (DEAS) procedure~\cite{Legeza2003order}, highly entangled orbitals are selected as an active space and used to construct the states of the environment block in the warm-up procedure.
In its extension, CI-DEAS~\cite{Barcza2011fiedler}, information on the excitation levels used in CI is also exploited.
This approach has been reported to accelerate the convergence of DMRG for complicated molecular electronic structures~\cite{Keller2014accuracy}.
In contrast to these approaches, which do not use the CI wave function itself, the present method incorporates the SCI wave function, including its expansion coefficients, into the initial MPS by superposing it on a random MPS.
Finally, we note that a preprint posted on arXiv two days before the first preprint version of this work mentions starting the first sweep of DMRG from an MPS converted from the leading determinants of a CI calculation~\cite{Langkabel2026exadmrg}.
This option is close in spirit to the case $\eta = 1$ of the present method.
However, Ref.~\cite{Langkabel2026exadmrg} neither considers a superposition with a random MPS nor provides data or a systematic analysis of how such initial states affect the convergence of DMRG.

\subsection{Computational details}
\label{subsec:computational_details}
Here, we describe the details common to the DMRG calculations in Sec.~\ref{sec:results} and the SI.
We used PySCF (version 2.13.1)~\cite{Sun2018pyscf,Sun2020pyscf} to build the molecular data, perform restricted Hartree--Fock (RHF) calculations, and compute the electron integrals.
We used \blk{} (version 0.5.3) for DMRG~\cite{Zhai2023block2}.
In DMRG, we considered only the symmetries of the total electron number and the $z$ component of the total spin, and did not consider point-group symmetry or $SU(2)$ spin symmetry.
This is partly because common SCI packages do not consider $SU(2)$ symmetry and handle only the $S_z$ symmetry. The extension of the proposed method to DMRG with $SU(2)$ symmetry is discussed in Sec.~\ref{sec:summary}.
For the ordering of the molecular orbitals in DMRG, we used the Fiedler ordering~\cite{Barcza2011fiedler}, which is the default method of the orbital-reordering function of \blk. In \blk, this method reorders the molecular orbitals using the absolute values of the exchange integrals as a measure of the interaction (coupling strength) between orbitals, so that strongly interacting orbitals are placed close to each other.
A known technique to avoid local minima in DMRG is to add ``noise''~\cite{White2005noise,Hubig2015subspace}.
In \blk, the magnitude of the noise is specified by the parameter \texttt{noise}; based on the values in the \blk{} tutorial~(\url{https://block2.readthedocs.io/en/stable/tutorial/qc-hamiltonians.html#Introduction}, accessed 16 November 2026), we set it to $10^{-4}$ in the first four sweeps, $10^{-5}$ in the fifth to eighth sweeps, and $0$ thereafter.
DMRG was regarded as converged when, after at least 12 sweeps, the energy difference between adjacent sweeps was below $10^{-5}$ $E_\mathrm{h}$ three times in a row, with a maximum of 100 sweeps.
As cSCI, we used heat-bath configuration interaction (HBCI)~\cite{Holmes2016hci} implemented in PyCI (version 1.0.3)~\cite{Richer2024pyci}.
Unless otherwise noted, the cSCI (HBCI) wave functions were computed with an HBCI threshold of $2\times 10^{-3}$ $E_\mathrm{h}$.

We regard the result of a DMRG run as spin-contaminated when the expectation value of the total spin squared of the final state deviates from that of the target state by more than 0.01.
Since all the target states in this study are singlets, this condition reads $\ev{\hat{S}^2} > 0.01$.
We regard the difference between the mean DMRG energies over multiple runs with two initial states as statistically significant when it exceeds three times its standard error, $\sqrt{s_1^2/n_1 + s_2^2/n_2}$, where $s_k$ and $n_k$ ($k=1,2$) are the sample standard deviation and the number of runs for each initial state.
In this estimate, the runs with different initial states are treated as independent, and the standard error for $\ket{\psi_\mathrm{cSCI}^D}$, which is obtained from a single run as explained in Sec.~\ref{sec:results_pahs}, is taken to be zero.

\section{Results}
\label{sec:results}
In this section, we report the results of numerical calculations that evaluate the performance of QSCI-seeded DMRG.
We examined the effectiveness of the proposed method numerically for two representative classes of molecules, polycyclic aromatic hydrocarbons (PAHs) and transition-metal complexes, which can exhibit strong electron correlation and are typical targets of DMRG calculations.
In addition, as an example of a workflow of DMRG calculations using QSCI, we present a demonstration in which the correction from $N$-electron valence state second-order perturbation theory (NEVPT2)~\cite{Angeli2001nevpt2,Angeli2001scnevpt2,Angeli2002nevpt2} is applied to the results of QSCI-seeded DMRG.

\subsection{Polycyclic aromatic hydrocarbons (PAHs)}
\label{sec:results_pahs}
PAHs are organic molecules consisting of multiple fused aromatic rings; because they have $\pi$-conjugated systems with small gaps between the highest occupied and lowest unoccupied molecular orbitals, their electronic states are often strongly correlated (see, e.g., Ref.~\cite{Hachmann2007acenes} for the acenes).
We therefore performed benchmark calculations on PAHs to assess the performance of the proposed method.

Specifically, we considered seven molecules: perylene (\ce{C20H12}), pentacene (\ce{C22H14}), hexacene (\ce{C26H16}), heptacene (\ce{C30H18}), terrylene (\ce{C30H16}), ovalene (\ce{C32H14}), and octacene (\ce{C34H20}).
Their carbon skeletons are shown in Fig.~\ref{fig:molecules_pahs} of the SI.
For these molecules, we obtained three-dimensional nuclear coordinates from PubChem~\cite{Kim2025pubchem,Bolton2011pubchem3d}, determined the molecular plane ($xy$ plane) by a singular value decomposition of the coordinates relative to the centroid of the carbon atoms, and projected the coordinates onto this plane.
For the geometries thus obtained, we performed RHF/STO-3G calculations without point-group symmetry.
We then applied the atomic valence active space (AVAS) method~\cite{Sayfutyarova2017avas}, specifying the $2p_z$ orbitals of all the carbon atoms in the carbon skeleton (the reference basis was the minimal basis set implemented in PySCF as \texttt{minao}, and the threshold was 0.2).
This yielded the active space corresponding to the $\pi$ electrons and the AVAS molecular orbitals. The selected molecular orbitals coincided with the RHF $\pi$ orbitals.
In this way, we constructed the molecular Hamiltonians [Eq.~\eqref{eq: def of chem. Ham.}] for perylene (20 electrons in $N_O=20$ orbitals), pentacene (22 electrons in $N_O=22$ orbitals), hexacene (26 electrons in $N_O=26$ orbitals), heptacene (30 electrons in $N_O=30$ orbitals), terrylene (30 electrons in $N_O=30$ orbitals), ovalene (32 electrons in $N_O=32$ orbitals), and octacene (34 electrons in $N_O=34$ orbitals), and performed DMRG calculations.

\subsubsection{Results using classical SCI}
\begin{table}[tbp]
\caption{Number of spin-contaminated DMRG runs ($\ev{\hat{S}^2} > 0.01$) out of the runs with 20 random seeds. The left part shows the results for the PAHs with $\ket{\mathrm{randMPS}_D}$ as the initial state, and the right part shows those for the transition-metal complexes with $\ket{\mathrm{randMPS}_D}$ and $\ket{\mathrm{occ}_D}$ as the initial states. No run was spin-contaminated with the other initial states, i.e., $\ket{\mathrm{occ}_D}$ for the PAHs and $\ket{\Psi_D^{\eta=0.2}}$ and $\ket{\psi_\mathrm{cSCI}^D}$ for all the systems.}
\label{tab:contamination}
\begin{ruledtabular}
\begin{tabular}{lccc|llccc}
\multicolumn{4}{c|}{PAH ($\ket{\mathrm{randMPS}_D}$)} & \multicolumn{5}{c}{Transition-metal complexes ($\ket{\mathrm{randMPS}_D}$, $\ket{\mathrm{occ}_D}$)} \\
\hline
Molecule ($N_O$) & $D=128$ & $D=256$ & $D=512$ & Complex ($N_O$) & Initial state & $D=128$ & $D=256$ & $D=512$ \\
\hline
Perylene (20) & 15 & 5 & 6 & oxo-Mn(salen) (26) & $\ket{\mathrm{randMPS}_D}$ & 0 & 0 & 0 \\
Pentacene (22) & 10 & 8 & 8 &  & $\ket{\mathrm{occ}_D}$ & 0 & 0 & 0 \\
Hexacene (26) & 15 & 18 & 14 & Cr$_2$ (28) & $\ket{\mathrm{randMPS}_D}$ & 4 & 0 & 0 \\
Heptacene (30) & 12 & 20 & 17 &  & $\ket{\mathrm{occ}_D}$ & 0 & 0 & 0 \\
Terrylene (30) & 11 & 16 & 15 & \peroxo{} (32) & $\ket{\mathrm{randMPS}_D}$ & 10 & 3 & 0 \\
Ovalene (32) & 14 & 17 & 19 &  & $\ket{\mathrm{occ}_D}$ & 0 & 0 & 0 \\
Octacene (34) & 13 & 13 & 16 & \bisoxo{} (32) & $\ket{\mathrm{randMPS}_D}$ & 20 & 15 & 20 \\
 &  &  &  &  & $\ket{\mathrm{occ}_D}$ & 10 & 20 & 20 \\
\end{tabular}

\end{ruledtabular}
\end{table}

\begin{figure}[tbp]
\centering
\includegraphics[width=\linewidth]{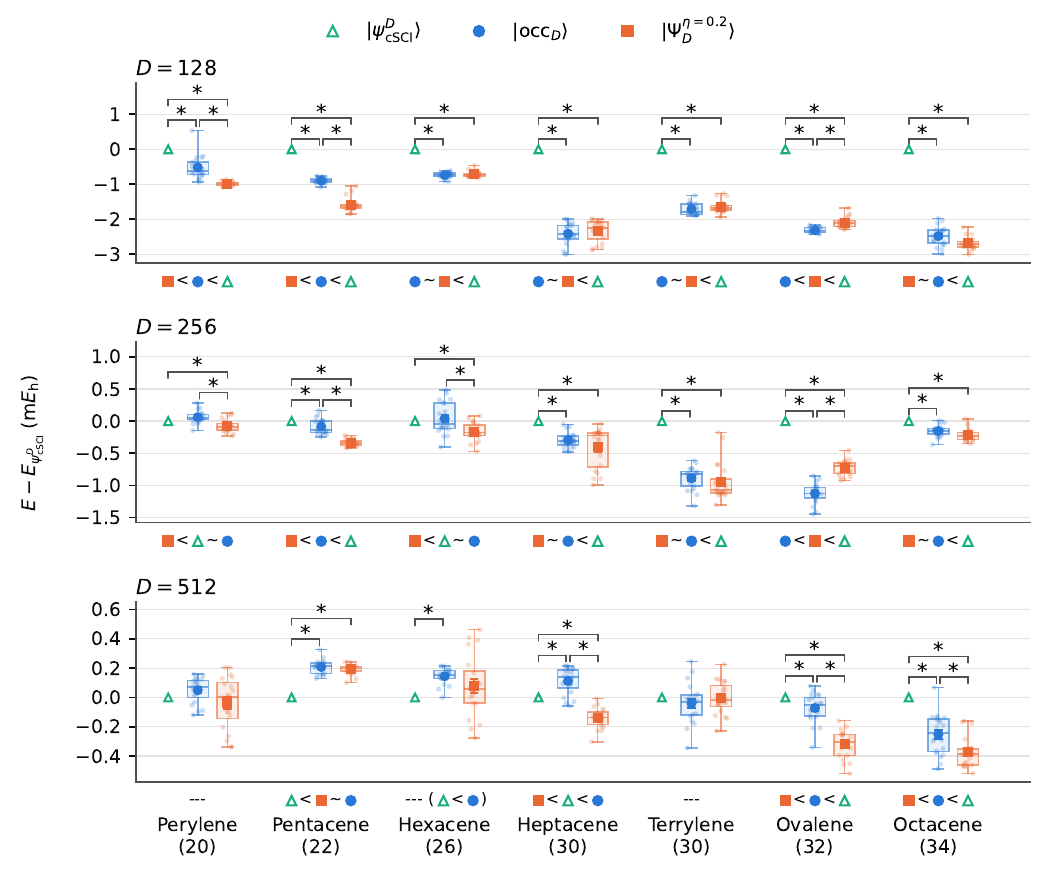}
\caption{Final DMRG energies for the investigated PAH molecules with three different initial states.
The vertical axis is the difference $E - E_{\psi_\mrm{cSCI}^D}$ (m$E_\mathrm{h}$), where $E_{\psi_\mrm{cSCI}^D}$ is the DMRG energy obtained with $\ket{\psi_\mathrm{cSCI}^D}$ (the cSCI wave function compressed to bond dimension $D$) as the initial state.
The open triangles (which lie at 0 by definition) show $E_{\psi_\mrm{cSCI}^D}$.
For $\ket{\mathrm{occ}_D}$ (circles) and $\ket{\Psi_D^{\eta=0.2}}$ (squares), the mean $\pm$ standard error ($s/\sqrt{n}$ with the sample standard deviation $s$) over $n=20$ random seeds is shown by the dark markers and error bars, behind which box plots (the box shows the interquartile range, the line in the box the median, and the whiskers the range from the minimum to the maximum) and the individual runs are overlaid in light colors.
Among the pairs of the three initial states, those whose difference in means exceeds three times its standard error are connected by brackets with *, which we interpret as statistically significant.
The symbols below each system list the three initial states in ascending order of their mean energies from left to right, connected by $<$ (significant difference) and $\sim$ (non-significant difference). When there is no significant difference among the three initial states, \texttt{---} is shown; when only the two initial states at the ends of the order differ significantly, their relation is added in parentheses after \texttt{---}.}
\label{fig:results_pahs}
\end{figure}

To examine the effect of SCI wave functions on the initial state of DMRG, we first used the cSCI wave function $\ket{\psi_\mrm{cSCI}}$ obtained by HBCI, a representative cSCI method. The details and results of HBCI are given in Sec.~\ref{sec:si_hbci} of the SI.
We performed DMRG calculations using the random MPS $\ket{\mrm{randMPS}_D}$, the occupation-informed random MPS $\ket{\mrm{occ}_D(\psi_\mrm{cSCI})}$, the proposed initial state $\ket{\Psi_{D}^{\eta=0.2}(\psi_\mrm{cSCI})}$, and the cSCI wave function itself compressed to bond dimension $D$, $\ket{\psi_\mrm{cSCI}^D}$ ($=\ket{\Psi_{D}^{\eta=1}(\psi_\mrm{cSCI})}$), as initial states.
Since the random MPS, the occupation-informed random MPS, and the proposed initial state contain randomness in their construction, we performed DMRG calculations for each of them with the same set of 20 different random seeds.
For $\ket{\psi_\mrm{cSCI}^D}$, which contains no randomness, we performed the calculation with only one seed.

With the random MPS $\ket{\mrm{randMPS}_D}$ as the initial state, the expectation value of the total spin squared, $\ev{\hat{S}^2}$, of the states obtained by DMRG often deviated considerably from 0 (singlet), indicating pronounced spin contamination.
As shown in Table~\ref{tab:contamination}, spin contamination occurred in a considerable fraction of the 20 random seeds.
In contrast, no contamination occurred for the other three initial states, $\ket{\mrm{occ}_D}$, $\ket{\Psi_{D}^{\eta=0.2}}$, and $\ket{\psi_\mrm{cSCI}^D}$.
We interpret this as indicating that incorporating the information of the SCI wave function into the initial state of DMRG in some form (the distribution over symmetry sectors or the wave function itself) can suppress spin contamination in DMRG calculations.

Next, the results of DMRG with the initial states that did not cause spin contamination, $\ket{\mrm{occ}_D}$, $\ket{\Psi_{D}^{\eta=0.2}}$, and $\ket{\psi_\mrm{cSCI}^D}$, are shown in Fig.~\ref{fig:results_pahs} and Table~\ref{tab:results_csci} in the SI.
Figure~\ref{fig:results_pahs} shows the mean and standard error of the DMRG energies for each initial state relative to the energy obtained with $\ket{\psi_\mrm{cSCI}^D}$ as the initial state, together with box plots and the individual runs.
We also indicate the cases where the difference between the mean DMRG energies exceeds three times its standard error, which we interpret as statistically significant, and we order the three initial states based on that criterion.
Our observations from these results are summarized as follows.
\begin{itemize}
\item For all initial states, DMRG gave energies about 10 to 80 m$E_\mathrm{h}$ lower than the cSCI energy itself. The differences in the converged DMRG energies among the initial states are at most a few m$E_\mathrm{h}$, and they are below 1 m$E_\mathrm{h}$ for the bond dimension $D=512$.
\item Although the trend is not monotonic and depends on the molecule, the energy differences among the initial states tend to be larger for smaller bond dimensions and larger numbers of orbitals $N_O$. We speculate that this is because a smaller bond dimension of the MPS gives less freedom in the optimization, so that the influence of the initial state becomes relatively large.
\item The SCI wave function compressed to bond dimension $D$, $\ket{\psi_\mrm{cSCI}^D}$, gives the lowest mean energy with a significant difference from the other initial states only in one of the 21 cases (seven molecules and three bond dimensions $D$), namely, pentacene ($N_O=22$) with $D=512$.
In contrast, in 17 cases, the mean energy with $\ket{\psi_\mrm{cSCI}^D}$ was significantly higher than that with at least one of the other initial states.
This suggests that, at least for these PAHs, using the SCI wave function itself as the initial state is not necessarily the best strategy, and that introducing randomness in some form tends to be better.
\item Comparing the results with $\ket{\mrm{occ}_D}$ and with the proposed $\ket{\Psi_{D}^{\eta=0.2}}$ as initial states, the former gave a statistically significantly lower mean energy in only 2 of the 21 cases (ovalene ($N_O=32$) with $D=128$ and 256), whereas the latter did so in 8 of the 21 cases.
\item For the small molecules (perylene and pentacene with $N_O=20$ and 22), $\ket{\Psi_{D}^{\eta=0.2}}$ gave lower energies for $D=128$ and 256, but the difference was not significant for $D=512$. For hexacene ($N_O=26$), $\ket{\Psi_{D}^{\eta=0.2}}$ gave a significantly lower energy than $\ket{\mrm{occ}_D}$ only for $D=256$, and the difference between the two was not significant for $D=128$ and 512.
\item In contrast, among the four relatively large molecules with $N_O \geq 30$, for three of them, heptacene ($N_O=30$), ovalene ($N_O=32$), and octacene ($N_O=34$), $\ket{\Psi_{D}^{\eta=0.2}}$ gave lower energies for $D=512$, although $\ket{\mrm{occ}_D}$ was better or comparable for $D=128$ and 256. For the remaining molecule, terrylene ($N_O=30$), no statistically significant difference between the two was found for any bond dimension.
One possible hypothesis for this observation is that (1) for these large molecules, the DMRG energy still depends strongly on the initial state even at $D=512$ because the freedom of optimization is still insufficient, but (2) for $D=128$ and 256, the MPS with bond dimension $D$ approximates the cSCI wave function too poorly for the initial state to be effective.
However, it is difficult to draw a clear conclusion from these data.
\end{itemize}

In summary, when the DMRG results depend noticeably on the initial state, which occurs for smaller $D$ in the smaller PAHs and even for $D=512$ in the larger ones, the initial state $\ket{\Psi_{D}^{\eta=0.2}}$, which incorporates the information of the SCI wave function, can reach lower energies than $\ket{\mrm{occ}_D}$, which incorporates only the occupation numbers, at least for some investigated cases.
We note that, although the bond dimensions used here ($D=128$, 256, and 512) are small compared with those of the largest DMRG calculations feasible on current computers ($D$ on the order of $10^4$ in terms of $U(1)$ bond dimensions)~\cite{Legeza2026advantage,Langkabel2026exadmrg}, the initial-state dependence may become noticeable even with such large bond dimensions for larger numbers of orbitals, in which case the proposed method may be useful.

\subsubsection{Results using QSCI}
\label{subsubsec:pah_qsci}
\begin{table}[tbp]
\caption{Properties of the QSCI wave functions used to generate the initial states of DMRG.
The upper row for each system shows the mean $\pm$ sample standard deviation over 20 random seeds of the difference (m$E_\mathrm{h}$) between the energy $E_\mathrm{QSCI}$, obtained by diagonalization in the space selected by sampling electron configurations in QSCI, and the variational energy $E_\mathrm{cSCI}$ of the cSCI wave function.
The lower row shows the mean over 20 seeds of the number of selected determinants, $N_\mathrm{det}$.
$N_\mathrm{det}^\mathrm{cSCI}$ is the number of determinants in the corresponding cSCI wave function.}
\label{tab:qsci_sampling}
\begin{ruledtabular}
\begin{tabular}{lcccc}
Molecule ($N_O$) & $N_\mathrm{shots}=10^4$ & $N_\mathrm{shots}=10^5$ & $N_\mathrm{shots}=10^6$ & $N_\mathrm{shots}=10^7$ \\
 & \multicolumn{4}{c}{upper: $E_\mathrm{QSCI} - E_\mathrm{cSCI}$ (m$E_\mathrm{h}$), lower: $N_\mathrm{det}$} \\
\hline
Perylene (20) & 59.1 $\pm$ 1.6 & 6.97 $\pm$ 0.33 & 0.127 $\pm$ 0.023 & 0.00107 $\pm$ 0.00050 \\
$N_\mathrm{det}^\mathrm{cSCI}=3{,}010$ & 866.8 & 2,185.1 & 2,916.6 & 2,994.5 \\
\hline
Pentacene (22) & 82.5 $\pm$ 1.4 & 10.85 $\pm$ 0.38 & 0.286 $\pm$ 0.023 & 0.00069 $\pm$ 0.00042 \\
$N_\mathrm{det}^\mathrm{cSCI}=4{,}297$ & 1,088.2 & 2,979.1 & 4,141.8 & 4,283.0 \\
\hline
Hexacene (26) & 116.1 $\pm$ 1.3 & 18.23 $\pm$ 0.61 & 0.318 $\pm$ 0.030 & 0.00060 $\pm$ 0.00027 \\
$N_\mathrm{det}^\mathrm{cSCI}=6{,}146$ & 1,374.2 & 4,273.3 & 5,992.1 & 6,135.7 \\
\hline
Heptacene (30) & 153.8 $\pm$ 1.9 & 30.66 $\pm$ 0.64 & 0.555 $\pm$ 0.045 & 0.00170 $\pm$ 0.00041 \\
$N_\mathrm{det}^\mathrm{cSCI}=9{,}215$ & 1,650.3 & 5,877.4 & 8,955.5 & 9,188.1 \\
\hline
\hline
oxo-Mn(salen) (26) & 59.4 $\pm$ 1.0 & 17.65 $\pm$ 0.39 & 1.317 $\pm$ 0.039 & 0.0166 $\pm$ 0.0028 \\
$N_\mathrm{det}^\mathrm{cSCI}=6{,}335$ & 632.5 & 2,450.8 & 5,291.2 & 6,168.4 \\
\hline
\bisoxo{} (32) & 71.3 $\pm$ 1.4 & 28.41 $\pm$ 0.39 & 5.439 $\pm$ 0.093 & 0.202 $\pm$ 0.013 \\
$N_\mathrm{det}^\mathrm{cSCI}=9{,}222$ & 500.5 & 2,051.5 & 5,654.6 & 8,607.9 \\
\end{tabular}

\end{ruledtabular}
\end{table}

\begin{figure}[tbp]
\centering
\includegraphics[width=\linewidth]{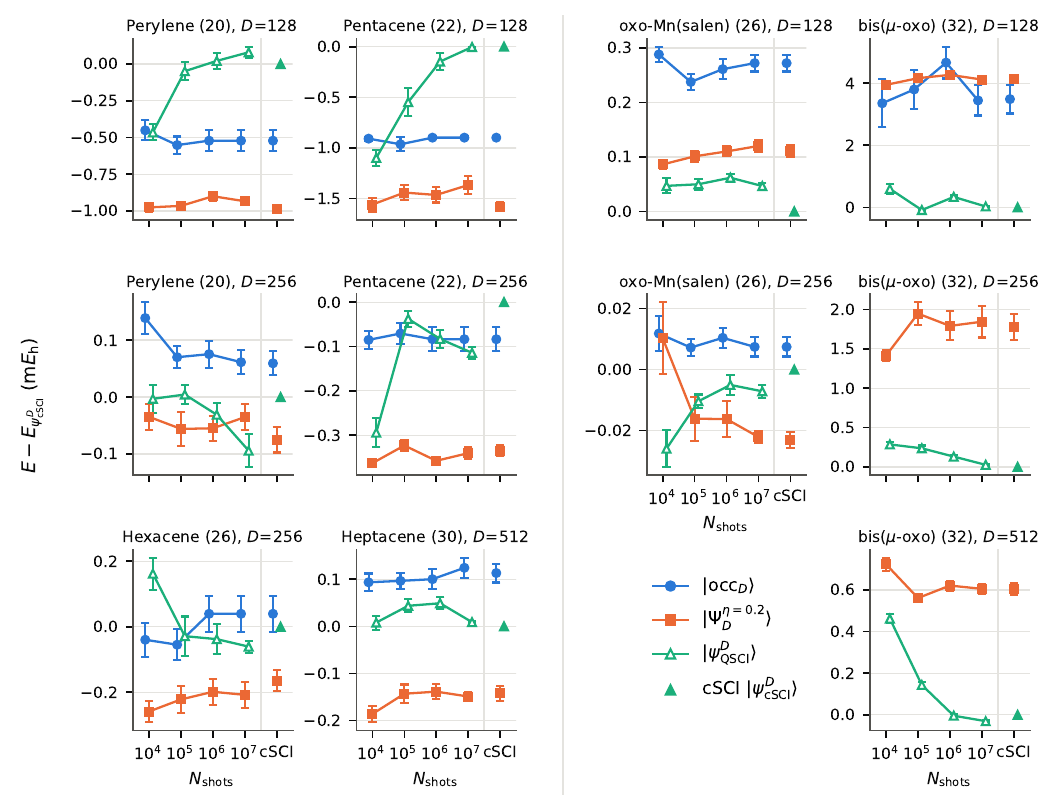}
\caption{Final DMRG energies with initial states derived from the QSCI wave functions constructed from $N_\mathrm{shots}$ samples.
The left two columns show the PAHs, and the right two columns show the transition-metal complexes; the number in parentheses in each panel is the number of orbitals $N_O$.
The vertical axis is the mean over 20 seeds of the difference $E - E_{\psi_\mathrm{cSCI}^D}$ (m$E_\mathrm{h}$) from the DMRG energy with $\ket{\psi_\mathrm{cSCI}^D}$ as the initial state under the same conditions, and the error bars show the standard errors.
At the right end of each panel, the results with the initial states constructed from the cSCI wave function (appearing in Figs.~\ref{fig:results_pahs} and \ref{fig:results_tms}) are shown for reference as ``cSCI''.
For \bisoxo{} with $D=128$, the value for $\ket{\mathrm{occ}_D}$ is the mean over only the 9--13 runs that are not spin-contaminated ($\ev{\hat{S}^2} \leq 0.01$), and for $D=256$ and 512, no points are shown for $\ket{\mathrm{occ}_D}$ because all 20 runs were contaminated. The values of each point, the sample standard deviations, and the status of spin contamination are given in Tables~\ref{tab:results_pahs_qsci} and \ref{tab:results_tms_qsci} of the SI.}
\label{fig:results_qsci}
\end{figure}

For several systems in which the proposed initial state constructed from the cSCI wave function was effective, i.e., gave significantly lower energies than $\ket{\mathrm{occ}_D}$, we performed DMRG calculations with initial states constructed from QSCI wave functions instead.
Specifically, we chose perylene ($N_O=20$) and pentacene ($N_O=22$) with $D=128$ and 256, hexacene ($N_O=26$) with $D=256$, and heptacene ($N_O=30$) with $D=512$.
Ovalene ($N_O=32$) and octacene ($N_O=34$) with $D=512$ were not examined because of the computational cost.
Since a naive simulation of a system with $N_O$ orbitals requires $2N_O$ qubits, it is difficult to classically simulate the quantum circuits that prepare the input state of QSCI for any of the systems considered here, all of which have $N_O \geq 20$.
We therefore did not simulate quantum circuits for any system, and instead performed simulations assuming that the cSCI (HBCI) wave function could be prepared as the input state of QSCI.
That is, expanding the cSCI wave function used above as $\ket{\psi_\mathrm{cSCI}} = \sum_{s_1, \dots, s_{N_O}} C_{s_1 \dots s_{N_O}}^{\mrm{cSCI}} \ket{s_1 \dots s_{N_O}}$, we randomly sampled electron configurations $s_1 \dots s_{N_O}$ with probabilities proportional to the weights $|C_{s_1 \dots s_{N_O}}^{\mrm{cSCI}}|^2$.
Then, all the distinct electron configurations that appeared in the $N_\mrm{shots}$ samples were used to define the subspace (rather than only the $R$ most frequent ones described in Sec.~\ref{subsec:review_qsci}), and the state $\ket{\psi_\mrm{QSCI}}$ obtained by diagonalizing the projected Hamiltonian in this subspace was used for constructing the initial states of DMRG.

We first show the properties of the obtained QSCI wave functions in Table~\ref{tab:qsci_sampling}.
For each of $N_\mrm{shots}=10^4$, $10^5$, $10^6$, and $10^7$, we performed the sampling 20 times with different random seeds and recorded the total number of selected electron configurations, $N_\mrm{det}$, and the energy $E_\mrm{QSCI}$ of the QSCI wave function obtained in the corresponding subspace.
For the PAHs, the difference between $E_\mrm{QSCI}$ and $E_\mrm{cSCI}$, the energy of the cSCI wave function, is still large for $N_\mrm{shots}=10^4$ and $10^5$, ranging from about 7 to 154 m$E_\mathrm{h}$, whereas it is below 1 m$E_\mathrm{h}$ for $N_\mrm{shots}=10^6$ and $10^7$.

Using the 20 QSCI wave functions $\ket{\psi_\mrm{QSCI}}$ obtained for each number of shots $N_\mrm{shots}$, we performed DMRG with the occupation-informed random MPS $\ket{\mrm{occ}_D(\psi_\mrm{QSCI})}$, the proposed initial state $\ket{\Psi_{D}^{\eta=0.2}(\psi_\mrm{QSCI})}$, and the QSCI wave function compressed to bond dimension $D$, $\ket{\psi_\mrm{QSCI}^D}$, as initial states, in the same way as in the above calculations with the cSCI wave functions.
Note that, in the case of QSCI, randomness is introduced even with $\ket{\psi_\mrm{QSCI}^D}$ as the initial state, because the electron configurations are sampled randomly.

Figure~\ref{fig:results_qsci} shows the DMRG energies for each initial state and each $N_\mrm{shots}$.
Detailed numerical data are given in Table~\ref{tab:results_pahs_qsci} of the SI.
These results show that the proposed initial state $\ket{\Psi_{D}^{\eta=0.2}(\psi_\mrm{QSCI})}$ outperforms the occupation-informed random MPS $\ket{\mrm{occ}_D(\psi_\mrm{QSCI})}$ for all the numbers of shots, as in the case of the cSCI wave functions (which correspond to the limit of $N_\mrm{shots} \to \infty$).
The differences are statistically significant except for hexacene with $D=256$ and $N_\mrm{shots}=10^5$.
It should be noted that this is the case even for $N_\mrm{shots}=10^4$ and $10^5$, where the energy of the QSCI wave function is less accurate than that of the cSCI wave function by about 7--154 m$E_\mathrm{h}$ (see Table~\ref{tab:qsci_sampling}).
This observation indicates that the proposed method may improve the converged DMRG energy even when the quality of the QSCI wave function is degraded by the limited number of samples.
The proposed method may therefore compensate for the limited accuracy of QSCI due to a finite number of samples, which is one of the limitations of QSCI on real quantum hardware, and could serve as a useful approach toward the practical use of quantum computers.

\subsection{Transition-metal complexes}
\label{sec:results_tms}
Molecules containing transition metals are well-known examples with strong multireference character, and many studies have assessed the performance of DMRG for them~\cite{Chan2011review,Wouters2014review,Olivares2015practice,Baiardi2020review}.
We performed numerical tests similar to those in the previous subsection for several molecules containing transition metals.
Specifically, we considered the oxo-Mn(salen) complex (36 electrons in $N_O=26$ orbitals), the \ce{Cr2} molecule (12 electrons in $N_O=28$ orbitals), and the \peroxo and \bisoxo complexes (26 electrons in $N_O=32$ orbitals). Their structures are shown in Fig.~\ref{fig:molecules_tms} of the SI.
The construction of each electronic Hamiltonian is described in detail in Sec.~\ref{sec:si_molecules} of the SI.

\subsubsection{Results using classical SCI}
\begin{figure}[tbp]
\centering
\includegraphics[width=\linewidth]{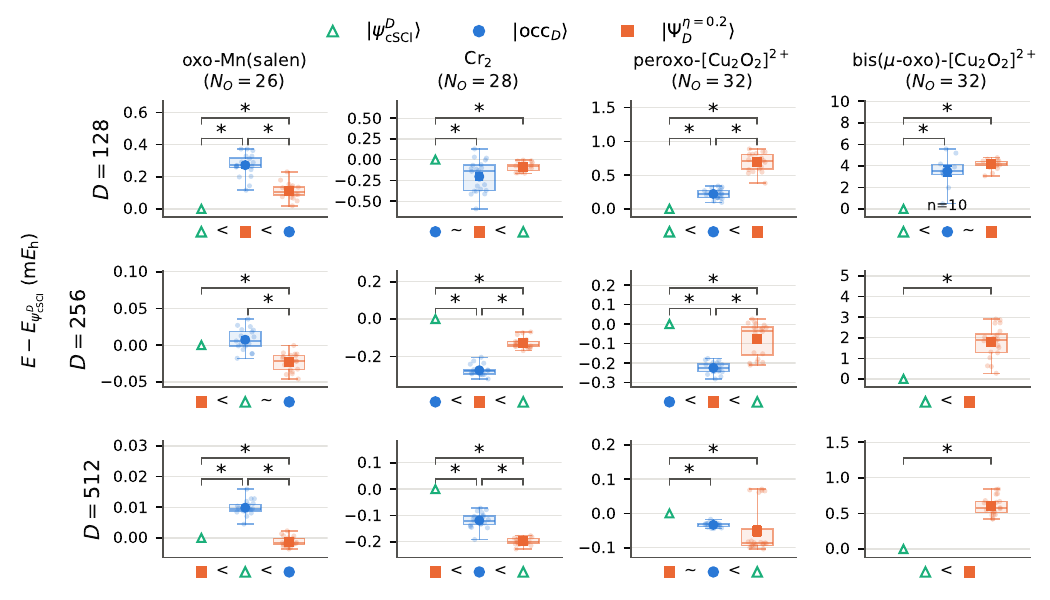}
\caption{Final DMRG energies for the transition-metal complexes. The symbols follow the same conventions as in Fig.~\ref{fig:results_pahs}, except that the spin-contaminated runs ($\ev{\hat{S}^2} > 0.01$) are excluded.
When fewer than 20 runs are free of spin contamination, the number of such runs is indicated by $n$ ($\ket{\mathrm{occ}_D}$ of \bisoxo with $D=128$), and when no run is free of spin contamination ($\ket{\mathrm{occ}_D}$ of \bisoxo with $D=256$ and 512), no data are shown.}
\label{fig:results_tms}
\end{figure}

We first describe the results with the initial states constructed from the cSCI (HBCI) wave functions.
As for the PAHs, we performed DMRG calculations with the random MPS $\ket{\mrm{randMPS}_D}$, the occupation-informed random MPS $\ket{\mrm{occ}_D(\psi_\mrm{cSCI})}$, the proposed initial state $\ket{\Psi_{D}^{\eta=0.2}(\psi_\mrm{cSCI})}$, and the cSCI wave function compressed to bond dimension $D$, $\ket{\psi_\mathrm{cSCI}^D}$, as initial states. Since the initial states other than $\ket{\psi_\mathrm{cSCI}^D}$ contain randomness, we performed calculations with 20 random seeds for each of them.
The numbers of spin-contaminated runs (out of 20) are summarized in Table~\ref{tab:contamination}.
Unlike the PAHs, spin contamination occurred for \bisoxo even with $\ket{\mrm{occ}_D}$, and all 20 runs were contaminated for $D=256$ and 512.
Figure~\ref{fig:results_tms} and Table~\ref{tab:results_csci} in the SI show the distributions of the DMRG energies for the transition-metal complexes in the same form as for the PAHs.
We observe the following from these results.
\begin{itemize}
  \item For the three complexes other than \bisoxo, the energy differences among the initial states are small, about 0.7 m$E_\mathrm{h}$ at most.
  \item In 5 of the 12 cases (oxo-Mn(salen) and \peroxo with $D=128$, and \bisoxo with all $D$), $\ket{\psi_\mathrm{cSCI}^D}$ gave a mean energy significantly lower than those with the other initial states, whereas this was the case in only one of the 21 cases for the PAHs.
  \item For oxo-Mn(salen) with $D=256$ and 512, the proposed $\ket{\Psi_D^{\eta=0.2}}$ gave the lowest energy with statistical significance, but the differences were small, about 0.03 m$E_\mathrm{h}$ at most.
  \item For \ce{Cr2}, $\ket{\mrm{occ}_D}$ gave the lowest energy for $D=256$ with statistical significance, whereas the proposed $\ket{\Psi_D^{\eta=0.2}}$ did so for $D=512$, which is the same trend as observed for the larger PAHs.
  \item For \peroxo, the initial state giving the lowest energy differed among $D=128$, 256, and 512. For $D=128$ and 256, $\ket{\mrm{occ}_D}$ gave lower energies than $\ket{\Psi_D^{\eta=0.2}}$ with statistical significance, but the difference between the two was not significant for $D=512$.
  \item For \bisoxo, fewer initial states can be compared because $\ket{\mrm{occ}_D}$ also suffers from spin contamination, but $\ket{\psi_\mathrm{cSCI}^D}$ gave clearly lower energies than $\ket{\Psi_D^{\eta=0.2}}$ for all $D$.
\end{itemize}

In summary, for the transition-metal complexes, the energetic advantage of the proposed $\ket{\Psi_D^{\eta=0.2}}$ is not necessarily as clear as for the PAHs.
Nevertheless, compared with $\ket{\mrm{occ}_D}$, the proposed state has the advantage of avoiding the spin contamination that occurred even with $\ket{\mrm{occ}_D}$ for \bisoxo, which highlights the significance of incorporating the SCI wave function itself, not only the occupation numbers.

\subsubsection{Results using QSCI}
As in Sec.~\ref{subsubsec:pah_qsci}, we examined whether the above results of DMRG with the initial states constructed from the cSCI wave functions for the transition-metal complexes can be reproduced with initial states constructed from QSCI wave functions.
We chose oxo-Mn(salen) with $D=128$ and 256, where the proposed initial state gave significantly lower energies than $\ket{\mrm{occ}_D}$, and \bisoxo with $D=128$, 256, and 512, where $\ket{\psi_\mathrm{cSCI}^D}$ gave significantly lower energies than $\ket{\Psi_D^{\eta=0.2}}$.
The oxo-Mn(salen) complex with $D=512$ was not examined because of the computational cost.
The settings of QSCI are the same as for the PAHs, and the properties of the obtained QSCI wave functions $\ket{\psi_\mathrm{QSCI}}$ are summarized in Table~\ref{tab:qsci_sampling}.
The resulting DMRG energies are shown in Fig.~\ref{fig:results_qsci} and Table~\ref{tab:results_tms_qsci} in the SI.
Except for two cases (oxo-Mn(salen) with $D=256$ and $N_\mrm{shots}=10^4$, and \bisoxo with $D=128$ and $N_\mrm{shots}=10^6$), the order of the mean DMRG energies with the initial states remained the same as that obtained with the cSCI wave functions.
Although it is not indicated in Table~\ref{tab:results_tms_qsci}, we also confirmed that, even in these two cases, the differences between the initial states whose order changed were smaller than three times their standard errors, i.e., not statistically significant.
This suggests that QSCI wave functions can be used to construct initial states for DMRG.

\subsection{DMRG-NEVPT2 calculation with QSCI-seeded DMRG for the peroxo and bis($\mu$-oxo) complexes}
\label{sec:results_nevpt2}
Finally, as an example of a quantum chemistry workflow using QSCI-seeded DMRG, we demonstrate a calculation in which the NEVPT2 correction is applied to DMRG energies~\cite{Guo2016nevpt2}.
NEVPT2 takes a multireference wave function in the active space as the zeroth-order reference and incorporates, by second-order perturbation theory, the dynamical correlation arising from excitations involving orbitals outside the active space~\cite{Angeli2001nevpt2,Angeli2001scnevpt2,Angeli2002nevpt2}.
Here, we used the strongly contracted variant of NEVPT2 (SC-NEVPT2) implemented in PySCF~\cite{Sun2018pyscf,Sun2020pyscf}.

We considered two structures of \ce{\{[Cu(NH3)3]2O2\}^{2+}} with \ce{NH3} ligands, the $\mu$-$\eta^2$:$\eta^2$-peroxo form and the bis($\mu$-oxo) form.
Unlike the \peroxo and \bisoxo models in the previous subsections, here we considered the full complexes including the ligands.
We used the coordinates given in the Supplementary Information of Ref.~\cite{Nishio2023rdm}, which are derived from the two end-point structures of model (3) in the Supporting Information of Ref.~\cite{Cramer2006cu2o2}.
We used the cc-pVDZ basis set, a total charge of $+2$, and the singlet spin state.
Following Ref.~\cite{Nishio2023rdm}, we used an active space of eight electrons in six orbitals, CAS(8e,6o), consisting of the $3d_{xy}$ orbitals of the two Cu atoms and the $2p_x$ and $2p_y$ orbitals of the two O atoms, and selected these orbitals by AVAS~\cite{Sayfutyarova2017avas} (the reference basis was \texttt{minao} in PySCF, and the threshold was 0.5).
These orbitals were then optimized by complete active space self-consistent field (CASSCF) calculations.
DMRG was performed for the active-space Hamiltonian with these CASSCF orbitals fixed.

For the input state and the electron configurations of QSCI for this system, we used the same ideal setting as in the previous subsections, except that the electron configurations were sampled according to the weights of the coefficients of the exact ground state of the active-space Hamiltonian (the CASCI solution) instead of the cSCI wave function.
The numbers of shots were $N_\mrm{shots}=50$, 200, and 1000.
Using the proposed initial state $\ket{\Psi_D^{\eta=0.2}(\psi_\mrm{QSCI})}$ constructed from the QSCI wave function $\ket{\psi_\mrm{QSCI}}$ obtained from these selected configurations, and $\ket{\mrm{randMPS}_D}$ for comparison, we performed DMRG with bond dimensions $D=8$ and 16 ten times each with different random seeds.
For $\ket{\Psi_D^{\eta=0.2}(\psi_\mrm{QSCI})}$, the electron configurations were also sampled anew for each run.
Using the resulting DMRG wave functions as reference wave functions, we computed the SC-NEVPT2 energies with PySCF.

We define the energy difference between the bis($\mu$-oxo) and peroxo forms as $\Delta E = E_\text{bis($\mu$-oxo)} - E_\mrm{peroxo}$.
For the exact CASCI solution, $\Delta E = 24.04$ kcal/mol, i.e., the peroxo form is more stable, whereas $\Delta E$ computed from the energies including the SC-NEVPT2 correction with the CASCI solution as the reference is $-3.02$ kcal/mol, i.e., the bis($\mu$-oxo) form is more stable.
This agrees qualitatively with the reversal of the relative stability by the complete active space second-order perturbation theory (CASPT2) correction for this molecule and this active space reported in Ref.~\cite{Nishio2023rdm}.

\begin{figure}[tbp]
\centering
\includegraphics{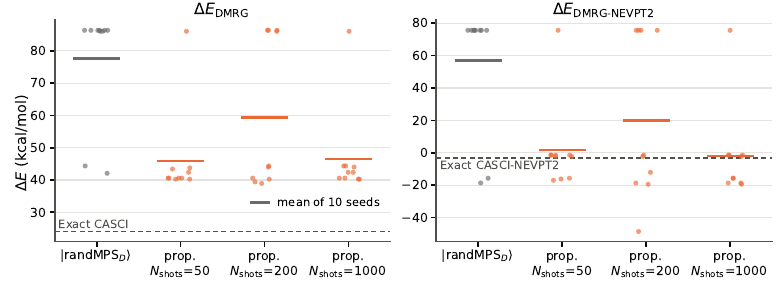}
\caption{Energy difference $\Delta E = E_\text{bis($\mu$-oxo)} - E_\mrm{peroxo}$ between the bis($\mu$-oxo) and peroxo forms of \ce{\{[Cu(NH3)3]2O2\}^{2+}}.
The left panel shows $\Delta E_\mathrm{DMRG}$, the difference in the energies of the reference wave functions (DMRG) used for NEVPT2, and the right panel shows $\Delta E_{\mathrm{DMRG}\text{-}\mathrm{NEVPT2}}$, the difference in the energies including the SC-NEVPT2 correction with these reference wave functions.
The points show the values obtained with the DMRG solutions with bond dimension $D=8$ started from $\ket{\mathrm{randMPS}_D}$ and $\ket{\Psi_D^{\eta=0.2}(\psi_\mathrm{QSCI})}$ as the reference wave functions; the ten results for ten random seeds are shown as individual points, and the horizontal bars show their means.
The dashed lines (Exact CASCI in the left panel and Exact CASCI-NEVPT2 in the right panel) show the values obtained with the exact ground state of the active-space Hamiltonian (the CASCI solution) as the reference wave function.}
\label{fig:nevpt2}
\end{figure}

Figure~\ref{fig:nevpt2} shows the results with the DMRG solutions as the reference for $D=8$.
Since $D=8$ is very small and the expressive power of the MPS is limited, the energy difference between the isomers computed from the converged DMRG energies, $\Delta E_\mrm{DMRG}$, deviates considerably from the exact CASCI value of $\Delta E = 24.04$ kcal/mol.
The energy difference including the SC-NEVPT2 correction computed from these DMRG results, $\Delta E_{\mrm{DMRG}\text{-}\mrm{NEVPT2}}$, also deviates considerably from the exact value with the CASCI reference, partly because the DMRG state with such a small bond dimension is not an eigenstate of the active-space Hamiltonian, which NEVPT2 assumes for the reference wave function.
Nevertheless, the figure shows that, with the proposed initial state, DMRG tends to converge to solutions with smaller deviations than with the random MPS.
We found that this improvement mainly comes from the fact that, for the bis($\mu$-oxo) form, DMRG started from the random MPS often converged to a singlet state nearly orthogonal to the exact ground state, whereas QSCI-seeded DMRG converged to states close to the ground state in most runs, many of which showed spin contamination ($\ev{\hat{S}^2}$ up to 0.37) because of the small bond dimension.
On the other hand, for $D=16$, both the random MPS and the proposed initial state gave solutions that agree with the exact CASCI values within numerical precision in all ten runs.
This is presumably because the active space of this model is as small as $N_O=6$, so that the MPS with $D=16$ is already sufficiently expressive to represent the exact CASCI solution, and the dependence on the initial state disappears.

The results discussed above demonstrate that the workflow of NEVPT2 calculations with QSCI-seeded DMRG as the reference works.
We note that, as in Ref.~\cite{Nishio2023rdm}, this is only a demonstration based on classical simulation of quantum computers with a very small active space, and the calculated values of $\Delta E$ here should not be regarded as a quantitative evaluation of the relative stability of the \ce{Cu2O2} structural isomers.

\section{Discussion, Summary and Outlook}
\label{sec:summary}
In this section, we first discuss several further aspects of the results and then summarize this study and give an outlook.

\begin{figure}[tbp]
\centering
\includegraphics[width=\linewidth]{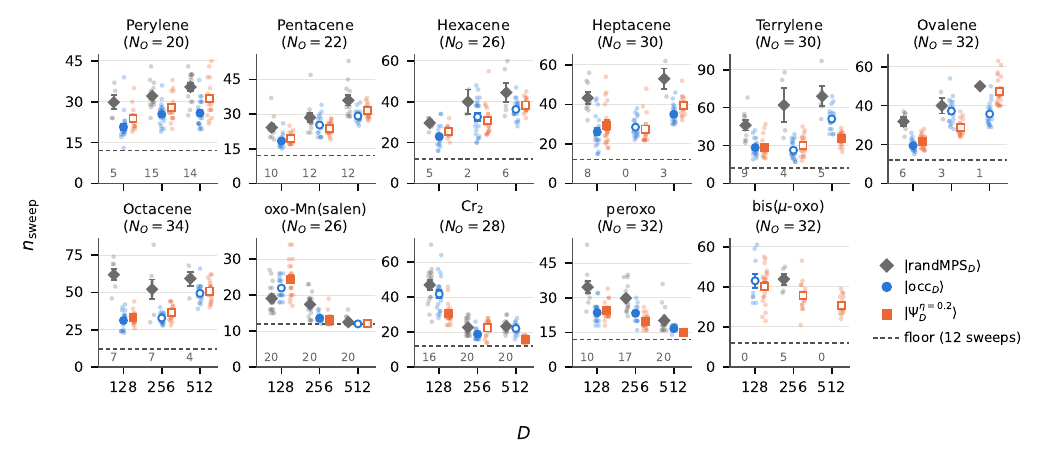}
\caption{Number of sweeps until DMRG convergence, $n_\mathrm{sweep}$.
Among the DMRG runs with 20 random seeds started from $\ket{\mathrm{randMPS}_D}$ (diamonds), $\ket{\mathrm{occ}_D(\psi_\mrm{cSCI})}$ (circles), and $\ket{\Psi_D^{\eta=0.2}(\psi_\mrm{cSCI})}$ (squares), those that are not spin-contaminated ($\ev{\hat{S}^2} \leq 0.01$) are shown individually as light points, and their mean $\pm$ standard error is shown by the dark markers and error bars.
The number at the bottom of each panel is the number of uncontaminated runs with $\ket{\mathrm{randMPS}_D}$.
The markers for $\ket{\mathrm{occ}_D}$ and $\ket{\Psi_D^{\eta=0.2}}$ are filled when the difference between their mean and that of $\ket{\mathrm{randMPS}_D}$ exceeds three times its standard error (regardless of the sign of the difference), and open otherwise.
For the conditions in which fewer than two runs with $\ket{\mathrm{randMPS}_D}$ are uncontaminated, the markers are open because the difference cannot be assessed.
The dashed line indicates the minimum number of sweeps set in this study (12 sweeps); note that most runs for oxo-Mn(salen) with $D=512$ stopped at this lower limit.}
\label{fig:convergence}
\end{figure}

First, while the numerical calculations in the previous section focused on the converged DMRG energies obtained with different initial states, another important aspect of DMRG is the speed of convergence, i.e., the number of sweeps required for convergence.
Figure~\ref{fig:convergence} and Table~\ref{tab:si_sweeps} in the SI show the differences in the number of sweeps to convergence among the initial states constructed from the cSCI wave functions (Sec.~\ref{sec:results}).
Compared with the number of sweeps averaged over the runs with the random MPS that were not spin-contaminated, DMRG with the occupation-informed random MPS and with the proposed initial state converged with fewer sweeps on average in almost all the conditions.
The number of sweeps was significantly smaller in 15 of 28 and 11 of 29 comparable conditions for the occupation-informed random MPS and the proposed initial state, respectively, whereas it was significantly larger only for the proposed initial state for oxo-Mn(salen) with $D=128$.
This is another advantage of the proposed initial state, which is also shared by the occupation-informed random MPS.
Although not shown in Table~\ref{tab:si_sweeps}, the difference in the number of sweeps between the two was statistically significant only in 8 of 31 conditions, and its sign was not consistent.

Second, in our numerical calculations, spin contamination occurred with the random MPS and, for \bisoxo, also with the occupation-informed random MPS as initial states, whereas no spin contamination was observed with the proposed initial state in Secs.~\ref{sec:results_pahs} and \ref{sec:results_tms}.
Avoiding spin contamination can be regarded as one of the important features of the proposed method. Spin contamination in DMRG may result from the optimization being trapped in a local minimum in which some symmetry sectors have been lost~\cite{Chan2004algorithm}.
We therefore examined in Sec.~\ref{sec:si_noise_ramp} of the SI two common techniques to avoid local minima.
One is to use larger values of the ``noise'' parameter than in the calculations presented above; this parameter determines the strength of the perturbation added to the density matrix~\cite{Chan2002dmrg,White2005noise,Hubig2015subspace,Wouters2014review}.
The other is to increase the bond dimension $D$ gradually during the sweeps~\cite{Wouters2014review,Olivares2015practice}.
However, neither technique was sufficiently effective in avoiding contamination.
We note that spin contamination can be excluded by construction in DMRG that exploits $SU(2)$ symmetry, as discussed in the outlook below.
Nevertheless, DMRG that conserves only $S_z$, as used in this study, is still used in some cases.
For example, a recent study of a model of the FeMo cofactor of nitrogenase employed spin-unrestricted DMRG, which conserves only $S_z$, to examine a large number of low-lying spin isomers~\cite{Zhai2026femoco}.

It is also known that the choice of molecular orbitals is important for the convergence of DMRG~\cite{Wouters2014review,Olivares2015practice,Ma2013natorb}.
In particular, localized orbitals can suppress the entanglement between molecular orbitals, so that more accurate DMRG energies may be obtained with the same bond dimension~\cite{Wouters2014review,Olivares2015practice,Baiardi2020review}.
While most of our calculations were based on RHF orbitals, Sec.~\ref{sec:si_orbital_localization} of the SI shows the results with Boys-localized orbitals~\cite{Foster1960boys}.
For the PAHs, Boys-localized orbitals greatly improved the convergence of DMRG: the converged energies became lower, and the dependence on the initial state disappeared.
For the transition-metal complexes, however, spin contamination still occurred with the random MPS for \bisoxo.
In the comparison between the occupation-informed random MPS, which was not spin-contaminated with these orbitals, and the proposed initial state, the latter was energetically advantageous (see Sec.~\ref{sec:si_orbital_localization} of the SI for details).
We also comment on another method to avoid spin contamination by adding a penalty term, i.e., by optimizing the operator $\hat{H} + \lambda \hat{S}^2$ (for finding singlet states), in which a penalty term on the total spin is added to the Hamiltonian $\hat{H}$ with a coefficient $\lambda$~\cite{Marti2008dmrg}.
We did not adopt this method in this study because (1) the convergence depends on the choice of $\lambda$, and both too small and too large values of $\lambda$ deteriorate the convergence~\cite{Fales2017spin,Weser2022spin}, and (2) while the proposed method can be expected to improve the converged energy, there is no particular reason to expect such an improvement from the penalty method.

Third, we remark on the choice of $\eta$ in the proposed wave function $\ket{\Psi_D^{\eta}}$.
The parameter $\eta$ controls the extent to which the SCI state is superposed on the random MPS, and the results with different values of $\eta$ are shown in Sec.~\ref{sec:si_eta} of the SI.
Among the examined values of $\eta$ (0.05, 0.1, 0.2, 0.3, 0.5, 0.8, and 0.9), spin contamination occurred only for $\eta=0.05$.
For $\eta$ from 0.1 to 0.3, the DMRG energies differed from those with $\eta=0.2$ by less than about 0.7 m$E_\mathrm{h}$, whereas larger values of $\eta$ gave higher energies in some cases.
We therefore adopted $\eta=0.2$ as the standard value in this study.

Fourth, the proposed initial state is not restricted to QSCI wave functions.
Most of the results in Sec.~\ref{sec:results} were obtained with classical SCI (HBCI) wave functions, with which the proposed state also avoided spin contamination and, in some cases, gave lower energies than the occupation-informed random MPS (Secs.~\ref{sec:results_pahs} and \ref{sec:results_tms}).
The proposed state can thus also serve as an initialization technique for purely classical DMRG calculations, independently of quantum computers.

Finally, we comment on recent approaches that combine quantum-computer outputs with DMRG.
In quantum-boosted DMRG (QB-DMRG)~\cite{Algorithmiq2026q4bio}, what the authors call ``quasistates,'' estimated from informationally complete measurements on a quantum device, are reportedly used as input to a tensor-network optimization with a fixed bond dimension.
This approach is close in spirit to the present method, although its details have not been published.
SqDMRG~\cite{Sugimoto2026sqdmrg} restricts the Hilbert space to the tensor product of fragment spaces constructed from the sampled determinants of SQD (or QSCI) and solves the projected Hamiltonian in this space by DMRG instead of direct diagonalization.
In contrast to this approach, the present method uses the QSCI wave function only to construct the initial state.
In other words, in the present method, the variational space of DMRG itself is not restricted by the configurations sampled in QSCI, and the subsequent optimization is performed in the full active space in the standard manner.

In summary, we have proposed QSCI-seeded DMRG, which uses SCI states (from QSCI or classical SCI) as part of the initial state of DMRG.
Using numerical examples of PAHs and transition-metal complexes with 20 to 34 orbitals, we showed that superposing the SCI state on the random MPS with a certain weight avoids spin contamination, which occurred with the random MPS in many cases and, for \bisoxo, even with the occupation-informed random MPS that incorporates only the occupation numbers of the SCI state.
In some cases, it also improves the converged energy significantly, albeit slightly, compared with the occupation-informed random MPS.
In addition, we demonstrated a workflow in which the results of QSCI-seeded DMRG are connected to NEVPT2 to compute the relative energy of structural isomers.

Possible future directions include the following.
First, the proposed method could be applied to DMRG incorporating $SU(2)$ symmetry~\cite{McCulloch2002su2,McCulloch2007mps,Sharma2012su2,Keller2016su2}, which excludes spin contamination by construction.
As noted in Sec.~\ref{subsec:computational_details}, common SCI packages treat only the $S_z$ symmetry, and this would require transforming the obtained SCI state into an $SU(2)$-symmetric form and converting it into an MPS.
It would be interesting to examine how much the proposed method improves the energy when spin contamination is explicitly prevented by $SU(2)$ symmetry.
Second, it is also important to perform the computational workflow using QSCI results obtained on actual quantum computers or using more realistic input states of QSCI.
In this study, we sampled electron configurations ideally from the cSCI or CASCI wave functions, and the effects of noise on actual hardware and of the limited quality of the QSCI input states that can be prepared need to be evaluated (see, e.g., Ref.~\cite{Shivpuje2026diazirine}).

\section*{Acknowledgements}
This work was supported by MEXT Quantum Leap Flagship Program (MEXTQLEAP) Grant No. JPMXS0120319794, the JST COI-NEXT Program Grant No. JPMJPF2014, and the JST ASPIRE Program Grant No. JPMJAP2319. 
A part of this work was supported by the Cross-ministerial Strategic Innovation Promotion Program (SIP), and JST Moonshot R\&D Grant No. JPMJMS256J.
WM thanks the Supercomputer Center, the Institute for Solid State Physics, the University of Tokyo, for allowing us to use their facilities. Part of the calculations were performed using the Genkai supercomputer of the Research Institute for Information Technology, Kyushu University, and the Miyabi supercomputer at the Information Technology Center, The University of Tokyo. This work was also achieved using the SQUID and OCTOPUS supercomputers at D3 Center, The University of Osaka.

\section*{Author contributions}
WM conceived the idea of using classical and quantum SCI states as initial states for DMRG calculations and supervised the research.
YON conceived the proposed initial state for DMRG calculations, conducted the numerical calculations, and wrote the manuscript with the help of Claude Code and Codex (see the AI statement below).
SN supervised the research and provided guidance throughout the study.
All authors critically checked, modified, and approved the final version of the manuscript.

\section*{Data availability statement}
The data that support the findings of this study are available from the corresponding author upon reasonable request.

\section*{Competing interests}
The authors declare no competing interests.

\section*{AI statement}
Claude Code and Codex were used as aids in this study.
These AI models were used for writing the code for the numerical calculations, for aggregating the calculation results and generating the figures and tables, and for checking the consistency between the statements in the manuscript and the numerical results.
They were also used for translating the manuscript, which was written in Japanese by humans, into English and for proofreading the English.
All the code and statements in the manuscript were critically reviewed by humans, and the authors take full responsibility for the final content.

\bibliography{references}

\clearpage
\begin{center}
{\large\bfseries Supplementary Information for\\
``\papertitle''}
\end{center}

\setcounter{section}{0}
\setcounter{table}{0}
\setcounter{figure}{0}
\setcounter{equation}{0}
\renewcommand{\thesection}{S\arabic{section}}
\renewcommand{\thetable}{S\arabic{table}}
\renewcommand{\thefigure}{S\arabic{figure}}
\renewcommand{\theequation}{S\arabic{equation}}
\renewcommand{\theHsection}{S\arabic{section}}
\renewcommand{\theHtable}{S\arabic{table}}
\renewcommand{\theHfigure}{S\arabic{figure}}
\renewcommand{\theHequation}{S\arabic{equation}}

\section{Construction of the random MPS}
\label{sec:si_random_mps}
As introduced in the main text, the quantum numbers of the electron number and the $z$ component of the total spin, $N_\mrm{e}^{(i)}(\alpha_i)$ and $S_z^{(i)}(\alpha_i)$, can be assigned to the legs $\alpha_{i-1}$ and $\alpha_i$ of the tensor $A^{[i]s_i}_{\alpha_{i-1}\alpha_i}$ at each site $i$ of a matrix product state (MPS) with bond dimension $D$.
In this section, we explain how the distribution of these quantum numbers over the $D$ values of the index $\alpha_i = 1, \ldots, D$, i.e., the distribution over symmetry sectors, is determined for the random MPS and for the occupation-informed random MPS.

In the canonical form of an MPS~\cite{Schollwock2011mps}, each value of the index $\alpha_i$ corresponds to a Schmidt vector obtained when the system is divided into the left subsystem consisting of orbitals $1,\ldots,i$ and the right subsystem consisting of orbitals $i+1,\ldots,N_O$.
The Schmidt vectors of the left subsystem can be chosen as eigenstates of the electron-number and $S_z$ operators restricted to the subsystem, and their quantum numbers can be identified with the symmetry sector $(N_\mrm{e}^{(i)}(\alpha_i), S_z^{(i)}(\alpha_i))$ of the index $\alpha_i$.
In the following, we therefore label the symmetry sector of $\alpha_i$ by the pair $\mathbf{q}=(N_\uparrow, N_\downarrow)$ of the numbers of up- and down-spin electrons in the quantum state represented by the Schmidt vector of the left subsystem, so that $N_\mrm{e}^{(i)}(\alpha_i)=N_\uparrow+N_\downarrow$ and $S_z^{(i)}(\alpha_i)=(N_\uparrow-N_\downarrow)/2$.
Denoting by $D_i(\mathbf{q})$ the number of values of $\alpha_i$ that belong to sector $\mathbf{q}$, the dimension of bond $i$ is $D_i=\sum_{\mathbf{q}} D_i(\mathbf{q})$.
We also denote the number of electron configurations in sector $\mathbf{q}$ among the $4^i$ electron configurations of the left subsystem by
\begin{equation}
d_i(\mathbf{q}) = \binom{i}{N_\uparrow}\binom{i}{N_\downarrow}.
\end{equation}
This is the dimension of the Hilbert space of the left subsystem restricted to sector $\mathbf{q}$ when point-group symmetry is not considered, and $D_i(\mathbf{q})$ never exceeds it.

Both the random MPS and the occupation-informed random MPS are generated by the function \getrandommps{...} of \blk{} (version 0.5.3)~\cite{Zhai2023block2}, which determines the number of indices belonging to each sector, $D_i(\mathbf{q})$ (the distribution over symmetry sectors).
The MPS is then generated by filling with random numbers only the elements that can be nonzero in the block structure given by this distribution.
The two initial states differ only in how $D_i(\mathbf{q})$ is determined.

\subsection{Random MPS}
When \texttt{occs} is not given to \getrandommps{...}, \blk{} distributes the bond dimension $D$ among the sectors in proportion to $d_i(\mathbf{q})$:
\begin{equation}
D_i(\mathbf{q}) =
\begin{cases}
d_i(\mathbf{q}) & \left(\sum_{\mathbf{q}'} d_i(\mathbf{q}') \le D\right), \\
\left\lceil D \times d_i(\mathbf{q}) \big/ \sum_{\mathbf{q}'} d_i(\mathbf{q}') \right\rceil & (\text{otherwise}).
\end{cases}.
\end{equation}
Here, $\lceil x \rceil$ is the ceiling function, which returns the smallest integer greater than or equal to $x$.
Note that this distribution uses no information on the Hamiltonian to be solved or on the target eigenstate.

With this distribution, however, the bond dimension $D_i = \sum_{\mathbf{q}} D_i(\mathbf{q})$ can exceed the specified bond dimension $D$, because the ceiling function assigns at least one index to sector $\mathbf{q}$ even when $D \times d_i(\mathbf{q}) \big/ \sum_{\mathbf{q}'} d_i(\mathbf{q}') < 1$.
In fact, the bond dimension of the MPS obtained from this distribution, after conversion to the canonical form, was considerably larger than the specified $D$; for octacene ($N_O=34$) with $D=128$, it was as large as 408 (3.19 times $D$).
In this study, to start from the same bond dimension $D$ as the other initial states, we truncated the bond dimension of this MPS to $D$ by a standard MPS compression procedure (successive singular value decompositions starting from the tensor at one end)~\cite{Schollwock2011mps} and normalized it; we used the resulting state as the random MPS $\ket{\mrm{randMPS}_D}$.
Since this compression also uses no information on the Hamiltonian, the distribution over symmetry sectors of $\ket{\mrm{randMPS}_D}$ contains no information on the Hamiltonian or its ground state other than its quantum numbers $(N_\mrm{e}, S_z)$.

\subsection{Occupation-informed random MPS}

For the occupation-informed random MPS $\ket{\mrm{occ}_D}$, $D_i(\mathbf{q})$ is determined from the occupation number of each orbital $o$, $n_o^\mrm{SCI} = \ev{\hat{n}_o}{\psi_\mrm{SCI}}$, calculated from the selected configuration interaction (SCI) wave function $\ket{\psi_\mrm{SCI}}$.
To this end, the up- and down-spin orbitals of each orbital $o$ are regarded as being occupied independently with probability $a_o=n_o^\mrm{SCI}/2$, and the probabilities $p_o(s_o)$ that orbital $o$ takes the four local states, i.e., empty ($s_o=0$), occupied only by an up-spin electron ($s_o=1$), occupied only by a down-spin electron ($s_o=2$), and doubly occupied ($s_o=3$), are set to $p_o(0)=(1-a_o)^2$, $p_o(1)=a_o(1-a_o)$, $p_o(2)=a_o(1-a_o)$, and $p_o(3)=a_o^2$, respectively.
Furthermore, regarding the orbitals as independent of each other, the weight $w_i(\mathbf{q})$ of sector $\mathbf{q}$ is defined as the probability that the left subsystem is in sector $\mathbf{q}$ and the right subsystem has the quantum numbers needed to reach the target quantum numbers of the whole system, i.e., $\mathbf{q}_\mrm{comp} = \mathbf{q}_\mrm{target} - \mathbf{q}$, where $\mathbf{q}_\mrm{target}$ is the sector of the target state.
Specifically, the probabilities that the left subsystem is in sector $\mathbf{q}$ and that the right subsystem is in sector $\mathbf{q}_\mrm{comp}$ are given by
\begin{equation}
p_L(\mathbf{q}) = \sum_{(s_1,\dots,s_i) \in \mrm{config}_L(\mathbf{q})} \, \prod_{o=1}^{i} p_o(s_o), \quad
p_R(\mathbf{q}_\mrm{comp}) = \sum_{(s_{i+1},\dots,s_{N_O}) \in \mrm{config}_R(\mathbf{q}_\mrm{comp})} \, \prod_{o=i+1}^{N_O} p_o(s_o),
\end{equation}
where $\mrm{config}_{L}(\mathbf{q})$ [$\mrm{config}_{R}(\mathbf{q}_\mrm{comp})$] is the set of electron configurations $(s_1,\dots,s_i)$ [$(s_{i+1},\dots,s_{N_O})$] of the left (right) subsystem in sector $\mathbf{q}$ ($\mathbf{q}_\mrm{comp}$).
The weight is the product of these probabilities, $w_i(\mathbf{q}) = p_L(\mathbf{q})\, p_R(\mathbf{q}_\mrm{comp})$.
When constructing the random MPS, the distribution over the sectors is determined by counting the number of electron configurations realizing a given $\mathbf{q}$ with equal weights, i.e., as $d_i(\mathbf{q}) = \sum_{(s_1,\dots,s_i) \in \mrm{config}_L(\mathbf{q})} 1$.
On the other hand, the occupation-informed random MPS uses weights that reflect the ``frequency'' of each electron configuration realizing $\mathbf{q}$, calculated from the orbital occupation numbers, to determine the distribution.

Based on this weight $w_i(\mathbf{q})$, the distribution over the sectors for the occupation-informed random MPS is determined by
\begin{equation}
D_i(\mathbf{q}) = \min\left\{ \mrm{round}\left( D\, w_i(\mathbf{q}) \big/ \sum_{\mathbf{q}'} w_i(\mathbf{q}') \right),\ d_i(\mathbf{q}) \right\},
\end{equation}
where ``$\mrm{round}$'' denotes rounding to the nearest integer, unlike the ceiling function used for the random MPS.
Therefore, also in this case, the bond dimension $D_i = \sum_{\mathbf{q}} D_i(\mathbf{q})$ does not necessarily coincide with $D$, but we confirmed numerically that, unlike the random MPS, it does not greatly exceed $D$.
In fact, in all the cases calculated in this study, the bond dimension after conversion to the canonical form was at most $D+5$, i.e., at most 1.04 times $D$ (the largest ratio was found for \peroxo with Boys-localized orbitals and $D=128$, for which the bond dimension was 133).
Based on this observation, we used the MPS generated by \blk{} without compression.

In actual calculations, the distribution over the sectors can become unstable when some orbitals have occupation numbers very close to double occupation (2) or zero occupation (0); we therefore used the technique introduced as \texttt{cbias} in the official documentation of \blk{} (\url{https://block2.readthedocs.io/en/latest/user/advanced.html#initial-guess-with-occupation-numbers}, accessed 16 November 2026).
In this technique, the occupation numbers calculated from the SCI wave function are shifted by a constant $c=0.2$ away from 0 and 2, and the shifted values are passed to the argument \texttt{occs} of \getrandommps{...}:
\begin{equation}
\tilde{n}_o^\mrm{SCI} =
\begin{cases}
n_o^\mrm{SCI} - c & (n_o^\mrm{SCI} \ge 1), \\
n_o^\mrm{SCI} + c & (n_o^\mrm{SCI} < 1).
\end{cases}.
\end{equation}

\clearpage
\section{Molecules and active-space Hamiltonians}
\label{sec:si_molecules}

\begin{figure}[H]
\centering
\includegraphics[width=\linewidth]{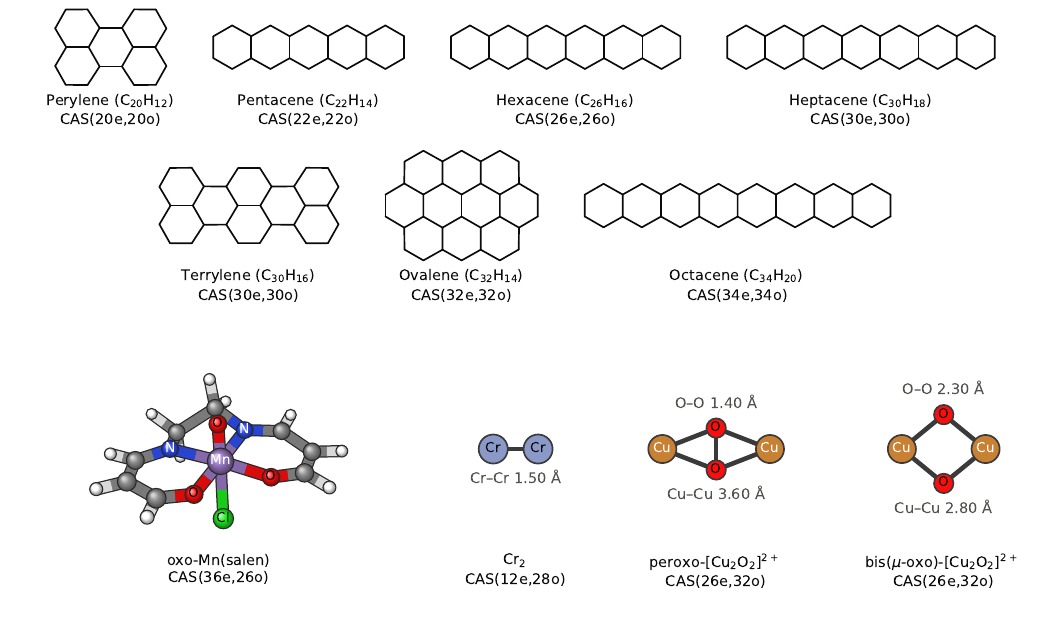}
\caption{Molecules used in the calculations and the sizes of their active spaces. The upper row shows the carbon skeletons of the seven polycyclic aromatic hydrocarbons (H atoms are not shown). The lower row shows the models of the four systems containing transition metals; for oxo-Mn(salen), the gray and white spheres represent C and H atoms, respectively. The seven molecules in the upper row and the four systems in the lower row are each drawn on a common scale, but the scales of the two rows are different.}
\label{fig:molecules_pahs}
\label{fig:molecules_tms}
\end{figure}

In this section, we describe the molecules used in the calculations of this study and the construction of their active spaces.
The polycyclic aromatic hydrocarbons (PAHs) and their active spaces have already been described in Sec.~\ref{sec:results_pahs} of the main text.
For the four systems containing transition metals, the Hamiltonians were constructed by selecting active orbitals from the orbitals of restricted Hartree--Fock (RHF) calculations (singlet, $S_z=0$) with PySCF~\cite{Sun2018pyscf,Sun2020pyscf}, following previous studies on these systems.
The active orbitals were canonical RHF orbitals except for oxo-Mn(salen), for which they were constructed by the atomic valence active space (AVAS) method~\cite{Sayfutyarova2017avas}, and they were not optimized by complete active space self-consistent field (CASSCF) calculations.
Below, we give details of the coordinates, basis sets, and choices of the active spaces for each system.

The active-space Hamiltonian of \ce{Cr2} follows the computational conditions for the RHF canonical orbitals in Table II of Ma and Ma~\cite{Ma2013natorb}. The Cr--Cr distance is 1.50~\AA{}, and the basis set is cc-pVTZ.
In the RHF calculation, we used the $D_{2h}$ point-group symmetry and fixed the numbers of occupied electrons in the irreducible representations to $(a_g, b_{3u}, b_{2u}, b_{1g}, b_{1u}, b_{2g}, b_{3g}, a_u) = (16, 6, 6, 2, 10, 4, 4, 0)$.
We froze 18 occupied orbitals [$(5, 2, 2, 0, 5, 2, 2, 0)$ orbitals in the irreducible representations in the same order] and used the 28 orbitals above them [$(6, 3, 3, 2, 6, 3, 3, 2)$ orbitals in the same order] as the active space, which gives a complete active space of 12 electrons in 28 orbitals, CAS(12e,28o).

For oxo-Mn(salen), we used the 25-atom model (MnC$_8$H$_{10}$N$_2$O$_3$Cl) of Ivanic et al.~\cite{Ivanic2004oxosalen}, which was also used by Wouters et al.~\cite{Wouters2014mnsalen}. The coordinates are those of the singlet structure optimized at the CASSCF(10e,10o)/6-31G* level given in the Supporting Information of Ivanic et al., rotated rigidly so that the conjugated plane lies in the $xy$ plane.
The basis set is 6-31G* (254 spherical-harmonic basis functions), and no point-group symmetry was used.
As for the PAHs in the main text, the active space was selected by AVAS. The reference atomic orbitals were the $3d$ orbitals of Mn, the $2p$ orbitals of the three O atoms, the $2p$ orbitals of the two N atoms, and the $2p_z$ orbitals of the six conjugated carbon atoms of salen, and the threshold was 0.3.
These reference atomic orbitals were chosen so as to cover the 22 orbitals in Table I of Ref.~\cite{Wouters2014mnsalen}.
As a result, 18 occupied and 8 unoccupied orbitals, 26 orbitals in total, were selected, which gives CAS(36e,26o).
Wouters et al. selected the active orbitals by the occupation numbers of the natural orbitals obtained from a low-accuracy density matrix renormalization group (DMRG) calculation, which gave CAS(28e,22o), whereas AVAS does not use occupation numbers and selects orbitals by the magnitude of their components of the reference atomic orbitals.
Our active space contains four more occupied orbitals than that of Wouters et al., which mainly consist of the in-plane $2p$ orbitals of the coordinating atoms of salen (two O and two N atoms).
In addition, Wouters et al. used the natural orbitals of DMRG self-consistent field calculations, whereas we did not optimize the orbitals.
Therefore, the active orbitals used here differ from theirs in both the number and the character of the orbitals.

The \peroxo and \bisoxo systems are \ce{[Cu2O2]^{2+}} cores without ligands, with a total charge of $+2$.
The coordinates are the two end-point structures of the isomerization pathway given in the Supporting Information of Cramer et al.~\cite{Cramer2006cu2o2}: Cu--Cu 2.80~\AA{} and O--O 2.30~\AA{} for \bisoxo, and Cu--Cu 3.60~\AA{} and O--O 1.40~\AA{} for \peroxo.
The basis set we adopted is the all-electron def2-SVP, and the $D_{2h}$ point-group symmetry was used in the RHF calculations.
The active orbitals were selected according to the list of active orbitals of CAS(26e,32o) in Table VII of Marti et al.~\cite{Marti2008dmrg}, using set 1 for \bisoxo and set 2 for \peroxo.
Marti et al. used the ECP10MDF effective core potential for Cu and atomic natural orbital basis sets, together with CASSCF natural orbitals, whereas we used the all-electron def2-SVP basis set and RHF orbitals without optimization.
As a result, although the active orbitals were selected from the same irreducible representations as in Ref.~\cite{Marti2008dmrg}, the orbitals themselves are not identical to theirs.

\clearpage
\section{Details and results of classical SCI}
\label{sec:si_hbci}
The classical SCI (cSCI) wave functions in this study were calculated by heat-bath configuration interaction (HBCI)~\cite{Holmes2016hci} implemented in PyCI~\cite{Richer2024pyci}, which we built for macOS from the source code of version 1.0.3.
Let $\mathcal{C}_k$ be the set of determinants (electron configurations) $\ket{d}$ selected at the $k$th iteration, and let $\ket{\Psi_k} = \sum_{\ket{d} \in \mathcal{C}_k} c_d \ket{d}$ be the lowest eigenstate obtained by diagonalizing the Hamiltonian projected onto $\mathrm{span}\,\mathcal{C}_k$.
Using a threshold $\epsilon$ that has the dimension of energy, the set for the next iteration is given by
\begin{equation}
\mathcal{C}_{k+1} = \mathcal{C}_k \cup \left\{ \ket{d'} \notin \mathcal{C}_k \;\middle|\; \max_{\ket{d} \in \mathcal{C}_k} \left| \mel{d'}{\hat{H}}{d}\, c_d \right| > \epsilon \right\}.
\label{eq:si_hbci_selection}
\end{equation}
The iteration was stopped when $\mathcal{C}_{k+1} = \mathcal{C}_k$, i.e., when no determinant was added, and the $\ket{\Psi_k}$ at that point was used as the cSCI wave function, whose variational energy is denoted by $E_\mathrm{cSCI}$.
In this study, we used $\epsilon=2\times10^{-3}$ $E_\mathrm{h}$ for all the systems. %
For all the systems, the iteration was started from the single RHF determinant, i.e., the determinant in which all the occupied RHF orbitals are doubly occupied.
Table~\ref{tab:si_hci_summary} summarizes the HBCI wave functions obtained for the systems.
We note that since the determinants are selected individually without spin adaptation, the HBCI wave functions are not exact eigenstates of $\hat{S}^2$ and their values of $\langle \hat{S}^2 \rangle$ deviate slightly from zero.
This small deviation is a property of the HBCI wave functions themselves and is distinct from the spin contamination of the final DMRG states discussed in the main text.

\begin{table}[ht]
\caption{Summary of the HBCI wave functions ($\epsilon=2\times10^{-3}$ $E_\mathrm{h}$) used in this study. $N_\mathrm{det}$ is the number of selected determinants, and $E_\mathrm{cSCI} - E_\mathrm{HF}$ is the difference between the variational energy of HBCI and the RHF energy. $w_\mathrm{max}$ is the weight of the determinant with the largest weight (the squared coefficient normalized so that the weights sum to one), and $N_\mathrm{det}^{90\%}$ and $N_\mathrm{det}^{99\%}$ are the numbers of determinants needed for the cumulative weight, summed in descending order of weight, to reach 0.90 and 0.99, respectively. $\langle \hat{S}^2 \rangle$ is the expectation value of the total spin squared of the obtained wave function.}
\label{tab:si_hci_summary}
\begin{ruledtabular}
\begin{tabular}{lrrcrrc}
Molecule ($N_O$) & $N_\mathrm{det}$ & $E_\mathrm{cSCI} - E_\mathrm{HF}$ & $w_\mathrm{max}$ & $N_\mathrm{det}^{90\%}$ & $N_\mathrm{det}^{99\%}$ & $\langle \hat{S}^2 \rangle$ \\
 & & (m$E_\mathrm{h}$) & & & & \\
\hline
Perylene (20) & 3{,}010 & $-$257.786 & 0.758 & 190 & 1{,}597 & 0.0058 \\
Pentacene (22) & 4{,}297 & $-$291.494 & 0.714 & 353 & 2{,}442 & 0.0088 \\
Hexacene (26) & 6{,}146 & $-$324.434 & 0.720 & 684 & 4{,}047 & 0.0087 \\
Heptacene (30) & 9{,}215 & $-$356.455 & 0.717 & 1{,}220 & 6{,}433 & 0.0122 \\
Terrylene (30) & 9{,}823 & $-$338.668 & 0.741 & 1{,}036 & 6{,}429 & 0.0125 \\
Ovalene (32) & 12{,}086 & $-$348.917 & 0.745 & 1{,}425 & 8{,}288 & 0.0159 \\
Octacene (34) & 13{,}260 & $-$388.052 & 0.709 & 2{,}004 & 9{,}693 & 0.0163 \\
\hline
\hline
oxo-Mn(salen) (26) & 6{,}335 & $-$260.636 & 0.736 & 50 & 2{,}062 & 0.0090 \\
Cr$_2$ (28) & 5{,}268 & $-$468.536 & 0.718 & 51 & 1{,}517 & 0.0200 \\
\peroxo{} (32) & 5{,}083 & $-$248.028 & 0.826 & 5 & 584 & 0.0018 \\
\bisoxo{} (32) & 9{,}222 & $-$412.050 & 0.548 & 24 & 1{,}489 & 0.0065 \\
\end{tabular}

\end{ruledtabular}
\end{table}

\section{Detailed data of DMRG energies}
\label{sec:si_dmrg_energies}
In this section, we give the detailed numerical results of the DMRG calculations started from the initial states constructed from the cSCI and quantum-selected configuration interaction (QSCI) wave functions described in the main text.

First, Table~\ref{tab:results_csci} gives the final DMRG energies with the initial states constructed from the cSCI wave functions, which correspond to Figs.~\ref{fig:results_pahs} and \ref{fig:results_tms} of the main text.
Tables~\ref{tab:results_pahs_qsci} and \ref{tab:results_tms_qsci} give the final DMRG energies with the initial states constructed from the QSCI wave functions, which correspond to Fig.~\ref{fig:results_qsci} of the main text.
Table~\ref{tab:si_sweeps} gives the numbers of sweeps until the convergence of DMRG, which correspond to Fig.~\ref{fig:convergence} of the main text.

\begin{table}
\caption{Final DMRG energies (m$E_\mathrm{h}$) for the seven PAHs and the four transition-metal complexes with the initial states constructed from the cSCI wave functions.
The column for $\ket{\psi_\mathrm{cSCI}^D}$, which contains no randomness, shows the difference from the energy of the cSCI wave function, $E_\mathrm{cSCI}$.
The columns for $\ket{\mathrm{occ}_D}$ and $\ket{\Psi_D^{\eta=0.2}}$ show the mean $\pm$ sample standard deviation over 20 seeds of the difference $E - E_{\psi_\mathrm{cSCI}^D}$ from the energy obtained with $\ket{\psi_\mathrm{cSCI}^D}$ under the same conditions. For the transition-metal complexes, the mean and standard deviation were computed only from the DMRG runs that are not spin-contaminated ($\ev{\hat{S}^2} \leq 0.01$ for the final state), and the number of such runs is given in parentheses when it is smaller than 20. The conditions in which all the runs were contaminated are indicated by ---.
$\Delta$ is the difference between the means for $\ket{\Psi_D^{\eta=0.2}}$ and $\ket{\mathrm{occ}_D}$ $\pm$ its standard error.
In the columns for $\ket{\mathrm{occ}_D}$, $\ket{\Psi_D^{\eta=0.2}}$, and $\Delta$, $^{\dagger}$ indicates that the difference between the means exceeds three times its estimated error, which we regard as statistically significant (the estimated error of the value for $\ket{\psi_\mathrm{cSCI}^D}$ is taken to be zero).
Bold values indicate the lowest mean in each row among $\ket{\psi_\mathrm{cSCI}^D}$, $\ket{\mathrm{occ}_D}$, and $\ket{\Psi_D^{\eta=0.2}}$. The Order column lists the three initial states in ascending order of their means from left to right, where SCI, occ, and prop. are the abbreviations given in parentheses in the column headings. Adjacent initial states are connected by $<$ when the difference between their means exceeds three times its standard error and by $\sim$ otherwise. When none of the three pairs shows such a difference, --- is shown. When no adjacent pair but only the two ends show a significant difference, their relation is added in parentheses after ---.}
\label{tab:results_csci}
\begin{ruledtabular}
\begin{tabular}{lrccccc}
Molecule & $D$ & $\ket{\psi_\mathrm{cSCI}^D}$ (SCI) & $\ket{\mathrm{occ}_D}$ (occ) & $\ket{\Psi_D^{\eta=0.2}}$ (prop.) & $\Delta$ & Order \\
($N_O$) & & $E - E_\mathrm{cSCI}$ & $E - E_{\psi_\mathrm{cSCI}^D}$ & $E - E_{\psi_\mathrm{cSCI}^D}$ & $\bar{E}_{\Psi_D^{\eta=0.2}} - \bar{E}_{\mathrm{occ}_D}$ & (low $\to$ high) \\
\hline
Perylene & 128 & $-$15.656 & $-$0.521 $\pm$ 0.328$^{\dagger}$ & \textbf{\boldmath $-$0.987 $\pm$ 0.060}$^{\dagger}$ & $-$0.465 $\pm$ 0.075$^{\dagger}$ & prop. $<$ occ $<$ SCI \\
(20) & 256 & $-$36.104 & 0.059 $\pm$ 0.095 & \textbf{\boldmath $-$0.075 $\pm$ 0.102}$^{\dagger}$ & $-$0.134 $\pm$ 0.031$^{\dagger}$ & prop. $<$ SCI $\sim$ occ \\
 & 512 & $-$58.334 & 0.050 $\pm$ 0.087 & \textbf{\boldmath $-$0.036 $\pm$ 0.177} & $-$0.086 $\pm$ 0.044 & --- \\
\hline
Pentacene & 128 & $-$15.665 & $-$0.899 $\pm$ 0.077$^{\dagger}$ & \textbf{\boldmath $-$1.582 $\pm$ 0.199}$^{\dagger}$ & $-$0.684 $\pm$ 0.048$^{\dagger}$ & prop. $<$ occ $<$ SCI \\
(22) & 256 & $-$43.263 & $-$0.084 $\pm$ 0.119$^{\dagger}$ & \textbf{\boldmath $-$0.335 $\pm$ 0.054}$^{\dagger}$ & $-$0.251 $\pm$ 0.029$^{\dagger}$ & prop. $<$ occ $<$ SCI \\
 & 512 & \textbf{\boldmath $-$67.943} & 0.208 $\pm$ 0.047$^{\dagger}$ & 0.192 $\pm$ 0.034$^{\dagger}$ & $-$0.016 $\pm$ 0.013 & SCI $<$ prop. $\sim$ occ \\
\hline
Hexacene & 128 & $-$17.747 & \textbf{\boldmath $-$0.739 $\pm$ 0.080}$^{\dagger}$ & $-$0.720 $\pm$ 0.086$^{\dagger}$ & 0.019 $\pm$ 0.026 & occ $\sim$ prop. $<$ SCI \\
(26) & 256 & $-$46.091 & 0.040 $\pm$ 0.247 & \textbf{\boldmath $-$0.165 $\pm$ 0.145}$^{\dagger}$ & $-$0.204 $\pm$ 0.064$^{\dagger}$ & prop. $<$ SCI $\sim$ occ \\
 & 512 & \textbf{\boldmath $-$76.209} & 0.145 $\pm$ 0.055$^{\dagger}$ & 0.077 $\pm$ 0.211 & $-$0.068 $\pm$ 0.049 & --- (SCI $<$ occ) \\
\hline
Heptacene & 128 & $-$15.254 & \textbf{\boldmath $-$2.417 $\pm$ 0.306}$^{\dagger}$ & $-$2.341 $\pm$ 0.309$^{\dagger}$ & 0.076 $\pm$ 0.097 & occ $\sim$ prop. $<$ SCI \\
(30) & 256 & $-$44.916 & $-$0.296 $\pm$ 0.120$^{\dagger}$ & \textbf{\boldmath $-$0.404 $\pm$ 0.313}$^{\dagger}$ & $-$0.108 $\pm$ 0.075 & prop. $\sim$ occ $<$ SCI \\
 & 512 & $-$80.037 & 0.113 $\pm$ 0.090$^{\dagger}$ & \textbf{\boldmath $-$0.142 $\pm$ 0.069}$^{\dagger}$ & $-$0.255 $\pm$ 0.025$^{\dagger}$ & prop. $<$ SCI $<$ occ \\
\hline
Terrylene & 128 & $-$11.233 & \textbf{\boldmath $-$1.711 $\pm$ 0.171}$^{\dagger}$ & $-$1.639 $\pm$ 0.168$^{\dagger}$ & 0.072 $\pm$ 0.054 & occ $\sim$ prop. $<$ SCI \\
(30) & 256 & $-$33.747 & $-$0.888 $\pm$ 0.179$^{\dagger}$ & \textbf{\boldmath $-$0.948 $\pm$ 0.297}$^{\dagger}$ & $-$0.060 $\pm$ 0.078 & prop. $\sim$ occ $<$ SCI \\
 & 512 & $-$61.496 & \textbf{\boldmath $-$0.039 $\pm$ 0.137} & $-$0.004 $\pm$ 0.112 & 0.035 $\pm$ 0.040 & --- \\
\hline
Ovalene & 128 & $-$10.932 & \textbf{\boldmath $-$2.316 $\pm$ 0.079}$^{\dagger}$ & $-$2.101 $\pm$ 0.156$^{\dagger}$ & 0.215 $\pm$ 0.039$^{\dagger}$ & occ $<$ prop. $<$ SCI \\
(32) & 256 & $-$30.828 & \textbf{\boldmath $-$1.126 $\pm$ 0.157}$^{\dagger}$ & $-$0.726 $\pm$ 0.121$^{\dagger}$ & 0.400 $\pm$ 0.044$^{\dagger}$ & occ $<$ prop. $<$ SCI \\
 & 512 & $-$58.735 & $-$0.072 $\pm$ 0.101$^{\dagger}$ & \textbf{\boldmath $-$0.320 $\pm$ 0.096}$^{\dagger}$ & $-$0.248 $\pm$ 0.031$^{\dagger}$ & prop. $<$ occ $<$ SCI \\
\hline
Octacene & 128 & $-$13.110 & $-$2.483 $\pm$ 0.279$^{\dagger}$ & \textbf{\boldmath $-$2.691 $\pm$ 0.180}$^{\dagger}$ & $-$0.207 $\pm$ 0.074 & prop. $\sim$ occ $<$ SCI \\
(34) & 256 & $-$44.326 & $-$0.154 $\pm$ 0.092$^{\dagger}$ & \textbf{\boldmath $-$0.219 $\pm$ 0.094}$^{\dagger}$ & $-$0.065 $\pm$ 0.029 & prop. $\sim$ occ $<$ SCI \\
 & 512 & $-$80.684 & $-$0.252 $\pm$ 0.140$^{\dagger}$ & \textbf{\boldmath $-$0.375 $\pm$ 0.106}$^{\dagger}$ & $-$0.123 $\pm$ 0.039$^{\dagger}$ & prop. $<$ occ $<$ SCI \\
\hline
\hline
oxo-Mn(salen) & 128 & \textbf{\boldmath $-$58.083} & 0.272 $\pm$ 0.069$^{\dagger}$ & 0.111 $\pm$ 0.047$^{\dagger}$ & $-$0.161 $\pm$ 0.019$^{\dagger}$ & SCI $<$ prop. $<$ occ \\
(26) & 256 & $-$67.882 & 0.007 $\pm$ 0.014 & \textbf{\boldmath $-$0.023 $\pm$ 0.012}$^{\dagger}$ & $-$0.031 $\pm$ 0.004$^{\dagger}$ & prop. $<$ SCI $\sim$ occ \\
 & 512 & $-$73.049 & 0.010 $\pm$ 0.002$^{\dagger}$ & \textbf{\boldmath $-$0.001 $\pm$ 0.002}$^{\dagger}$ & $-$0.011 $\pm$ 0.001$^{\dagger}$ & prop. $<$ SCI $<$ occ \\
\hline
Cr$_2$ & 128 & $-$45.809 & \textbf{\boldmath $-$0.204 $\pm$ 0.193}$^{\dagger}$ & $-$0.089 $\pm$ 0.051$^{\dagger}$ & 0.114 $\pm$ 0.045 & occ $\sim$ prop. $<$ SCI \\
(28) & 256 & $-$56.126 & \textbf{\boldmath $-$0.275 $\pm$ 0.028}$^{\dagger}$ & $-$0.130 $\pm$ 0.028$^{\dagger}$ & 0.144 $\pm$ 0.009$^{\dagger}$ & occ $<$ prop. $<$ SCI \\
 & 512 & $-$61.350 & $-$0.119 $\pm$ 0.028$^{\dagger}$ & \textbf{\boldmath $-$0.198 $\pm$ 0.013}$^{\dagger}$ & $-$0.080 $\pm$ 0.007$^{\dagger}$ & prop. $<$ occ $<$ SCI \\
\hline
\peroxo{} & 128 & \textbf{\boldmath $-$9.053} & 0.221 $\pm$ 0.069$^{\dagger}$ & 0.690 $\pm$ 0.132$^{\dagger}$ & 0.469 $\pm$ 0.033$^{\dagger}$ & SCI $<$ occ $<$ prop. \\
(32) & 256 & $-$15.064 & \textbf{\boldmath $-$0.225 $\pm$ 0.029}$^{\dagger}$ & $-$0.075 $\pm$ 0.085$^{\dagger}$ & 0.150 $\pm$ 0.020$^{\dagger}$ & occ $<$ prop. $<$ SCI \\
 & 512 & $-$19.003 & $-$0.033 $\pm$ 0.006$^{\dagger}$ & \textbf{\boldmath $-$0.051 $\pm$ 0.070}$^{\dagger}$ & $-$0.018 $\pm$ 0.016 & prop. $\sim$ occ $<$ SCI \\
\hline
\bisoxo{} & 128 & \textbf{\boldmath 6.568} & 3.489 $\pm$ 1.467$^{\dagger}$ (10) & 4.144 $\pm$ 0.419$^{\dagger}$ & 0.655 $\pm$ 0.473 & SCI $<$ occ $\sim$ prop. \\
(32) & 256 & \textbf{\boldmath $-$10.000} & --- & 1.778 $\pm$ 0.757$^{\dagger}$ & --- & SCI $<$ prop. \\
 & 512 & \textbf{\boldmath $-$21.187} & --- & 0.604 $\pm$ 0.129$^{\dagger}$ & --- & SCI $<$ prop. \\
\end{tabular}

\end{ruledtabular}
\end{table}

\begin{table}
\caption{Final DMRG energies (m$E_\mathrm{h}$) with the initial states constructed from the QSCI wave functions (Table~\ref{tab:qsci_sampling} of the main text) for four PAHs. The columns for $\ket{\psi_\mathrm{SCI}^D}$, $\ket{\mrm{occ}_D}$, and $\ket{\Psi_D^{\eta=0.2}}$ show the mean $\pm$ sample standard deviation over 20 seeds of the difference $E - E_{\psi_\mathrm{cSCI}^D}$ from the energy obtained with $\ket{\psi_\mathrm{cSCI}^D}$ (a single run) under the same conditions.
The $N_\mathrm{shots}$ column gives the number of samples of electron configurations used to construct the QSCI wave function.
The last row (cSCI) for each $D$ shows the results obtained with the cSCI wave function instead of the QSCI wave function, which are the same as those in Table~\ref{tab:results_csci}.
The column for $\ket{\psi_\mathrm{SCI}^D}$ shows the results with $\ket{\psi_\mathrm{QSCI}^D}$, the QSCI wave function compressed to bond dimension $D$, as the initial state in the QSCI rows, and those with $\ket{\psi_\mathrm{cSCI}^D}$, the compressed cSCI wave function, in the cSCI rows (the value in the cSCI rows is 0 because it is the reference itself).
$\Delta$ is the difference between the means for $\ket{\Psi_D^{\eta=0.2}}$ and $\ket{\mathrm{occ}_D}$ $\pm$ its standard error.
$\Delta$ is negative in all the rows, and $|\Delta|$ exceeds three times its standard error (i.e., the difference is statistically significant) except in the row for hexacene with $D=256$ and $N_\mathrm{shots}=10^5$.
Bold values indicate the lowest mean in each row.}
\label{tab:results_pahs_qsci}
\begin{ruledtabular}
\begin{tabular}{lrlcccc}
Molecule & $D$ & $N_\mathrm{shots}$ & $\ket{\psi_\mathrm{SCI}^D}$ & $\ket{\mathrm{occ}_D}$ & $\ket{\Psi_D^{\eta=0.2}}$ & $\Delta$ \\
($N_O$) & & & $E - E_{\psi_\mathrm{cSCI}^D}$ & $E - E_{\psi_\mathrm{cSCI}^D}$ & $E - E_{\psi_\mathrm{cSCI}^D}$ & $\bar{E}_{\Psi_D^{\eta=0.2}} - \bar{E}_{\mathrm{occ}_D}$ \\
\hline
Perylene & 128 & $10^4$ & $-$0.465 $\pm$ 0.241 & $-$0.451 $\pm$ 0.306 & \textbf{\boldmath $-$0.976 $\pm$ 0.125} & $-$0.525 $\pm$ 0.074 \\
(20) &  & $10^5$ & $-$0.049 $\pm$ 0.274 & $-$0.552 $\pm$ 0.263 & \textbf{\boldmath $-$0.965 $\pm$ 0.121} & $-$0.414 $\pm$ 0.065 \\
 &  & $10^6$ & 0.021 $\pm$ 0.243 & $-$0.521 $\pm$ 0.328 & \textbf{\boldmath $-$0.899 $\pm$ 0.131} & $-$0.378 $\pm$ 0.079 \\
 &  & $10^7$ & 0.080 $\pm$ 0.169 & $-$0.521 $\pm$ 0.328 & \textbf{\boldmath $-$0.934 $\pm$ 0.070} & $-$0.412 $\pm$ 0.075 \\
 &  & cSCI & 0 & $-$0.521 $\pm$ 0.328 & \textbf{\boldmath $-$0.987 $\pm$ 0.060} & $-$0.465 $\pm$ 0.075 \\
\hline
 & 256 & $10^4$ & $-$0.003 $\pm$ 0.112 & 0.139 $\pm$ 0.125 & \textbf{\boldmath $-$0.035 $\pm$ 0.101} & $-$0.173 $\pm$ 0.036 \\
 &  & $10^5$ & 0.004 $\pm$ 0.071 & 0.070 $\pm$ 0.085 & \textbf{\boldmath $-$0.056 $\pm$ 0.132} & $-$0.126 $\pm$ 0.035 \\
 &  & $10^6$ & $-$0.031 $\pm$ 0.090 & 0.075 $\pm$ 0.105 & \textbf{\boldmath $-$0.055 $\pm$ 0.098} & $-$0.130 $\pm$ 0.032 \\
 &  & $10^7$ & \textbf{\boldmath $-$0.094 $\pm$ 0.128} & 0.061 $\pm$ 0.095 & $-$0.035 $\pm$ 0.100 & $-$0.096 $\pm$ 0.031 \\
 &  & cSCI & 0 & 0.059 $\pm$ 0.095 & \textbf{\boldmath $-$0.075 $\pm$ 0.102} & $-$0.134 $\pm$ 0.031 \\
\hline
Pentacene & 128 & $10^4$ & $-$1.099 $\pm$ 0.372 & $-$0.909 $\pm$ 0.092 & \textbf{\boldmath $-$1.560 $\pm$ 0.308} & $-$0.651 $\pm$ 0.072 \\
(22) &  & $10^5$ & $-$0.548 $\pm$ 0.617 & $-$0.964 $\pm$ 0.306 & \textbf{\boldmath $-$1.441 $\pm$ 0.319} & $-$0.477 $\pm$ 0.099 \\
 &  & $10^6$ & $-$0.146 $\pm$ 0.379 & $-$0.899 $\pm$ 0.077 & \textbf{\boldmath $-$1.465 $\pm$ 0.334} & $-$0.567 $\pm$ 0.077 \\
 &  & $10^7$ & $-$0.003 $\pm$ 0.010 & $-$0.899 $\pm$ 0.077 & \textbf{\boldmath $-$1.367 $\pm$ 0.389} & $-$0.469 $\pm$ 0.089 \\
 &  & cSCI & 0 & $-$0.899 $\pm$ 0.077 & \textbf{\boldmath $-$1.582 $\pm$ 0.199} & $-$0.684 $\pm$ 0.048 \\
\hline
 & 256 & $10^4$ & $-$0.294 $\pm$ 0.145 & $-$0.085 $\pm$ 0.091 & \textbf{\boldmath $-$0.363 $\pm$ 0.038} & $-$0.278 $\pm$ 0.022 \\
 &  & $10^5$ & $-$0.038 $\pm$ 0.082 & $-$0.071 $\pm$ 0.108 & \textbf{\boldmath $-$0.323 $\pm$ 0.054} & $-$0.253 $\pm$ 0.027 \\
 &  & $10^6$ & $-$0.083 $\pm$ 0.089 & $-$0.084 $\pm$ 0.119 & \textbf{\boldmath $-$0.358 $\pm$ 0.036} & $-$0.274 $\pm$ 0.028 \\
 &  & $10^7$ & $-$0.114 $\pm$ 0.062 & $-$0.084 $\pm$ 0.119 & \textbf{\boldmath $-$0.341 $\pm$ 0.058} & $-$0.257 $\pm$ 0.030 \\
 &  & cSCI & 0 & $-$0.084 $\pm$ 0.119 & \textbf{\boldmath $-$0.335 $\pm$ 0.054} & $-$0.251 $\pm$ 0.029 \\
\hline
Hexacene & 256 & $10^4$ & 0.162 $\pm$ 0.219 & $-$0.040 $\pm$ 0.234 & \textbf{\boldmath $-$0.259 $\pm$ 0.148} & $-$0.219 $\pm$ 0.062 \\
(26) &  & $10^5$ & $-$0.029 $\pm$ 0.269 & $-$0.055 $\pm$ 0.212 & \textbf{\boldmath $-$0.222 $\pm$ 0.186} & $-$0.167 $\pm$ 0.063 \\
 &  & $10^6$ & $-$0.038 $\pm$ 0.202 & 0.040 $\pm$ 0.247 & \textbf{\boldmath $-$0.199 $\pm$ 0.177} & $-$0.238 $\pm$ 0.068 \\
 &  & $10^7$ & $-$0.061 $\pm$ 0.083 & 0.040 $\pm$ 0.247 & \textbf{\boldmath $-$0.208 $\pm$ 0.174} & $-$0.248 $\pm$ 0.068 \\
 &  & cSCI & 0 & 0.040 $\pm$ 0.247 & \textbf{\boldmath $-$0.165 $\pm$ 0.145} & $-$0.204 $\pm$ 0.064 \\
\hline
Heptacene & 512 & $10^4$ & 0.008 $\pm$ 0.066 & 0.094 $\pm$ 0.084 & \textbf{\boldmath $-$0.186 $\pm$ 0.079} & $-$0.279 $\pm$ 0.026 \\
(30) &  & $10^5$ & 0.044 $\pm$ 0.060 & 0.097 $\pm$ 0.079 & \textbf{\boldmath $-$0.143 $\pm$ 0.088} & $-$0.240 $\pm$ 0.026 \\
 &  & $10^6$ & 0.049 $\pm$ 0.056 & 0.100 $\pm$ 0.095 & \textbf{\boldmath $-$0.139 $\pm$ 0.070} & $-$0.239 $\pm$ 0.026 \\
 &  & $10^7$ & 0.009 $\pm$ 0.010 & 0.124 $\pm$ 0.097 & \textbf{\boldmath $-$0.149 $\pm$ 0.044} & $-$0.273 $\pm$ 0.024 \\
 &  & cSCI & 0 & 0.113 $\pm$ 0.090 & \textbf{\boldmath $-$0.142 $\pm$ 0.069} & $-$0.255 $\pm$ 0.025 \\
\end{tabular}

\end{ruledtabular}
\end{table}

\begin{table}
\caption{Final DMRG energies (m$E_\mathrm{h}$) with the initial states constructed from the QSCI wave functions (Table~\ref{tab:qsci_sampling} of the main text) for two transition-metal complexes, shown in the same form as Table~\ref{tab:results_pahs_qsci}.
The arrangement of the rows and columns, the energy reference, and the rule for bold values are the same as in Table~\ref{tab:results_pahs_qsci}, except that the mean and sample standard deviation were computed only from the runs that are not spin-contaminated ($\ev{\hat{S}^2} \leq 0.01$), and the number of such runs is given in parentheses when it is smaller than 20.
The conditions in which all the runs were contaminated are indicated by ---.
}
\label{tab:results_tms_qsci}
\begin{ruledtabular}
\begin{tabular}{lrlcccc}
Molecule & $D$ & $N_\mathrm{shots}$ & $\ket{\psi_\mathrm{SCI}^D}$ & $\ket{\mathrm{occ}_D}$ & $\ket{\Psi_D^{\eta=0.2}}$ & $\Delta$ \\
($N_O$) & & & $E - E_{\psi_\mathrm{cSCI}^D}$ & $E - E_{\psi_\mathrm{cSCI}^D}$ & $E - E_{\psi_\mathrm{cSCI}^D}$ & $\bar{E}_{\Psi_D^{\eta=0.2}} - \bar{E}_{\mathrm{occ}_D}$ \\
\hline
oxo-Mn(salen) & 128 & $10^4$ & \textbf{\boldmath 0.047 $\pm$ 0.061} & 0.288 $\pm$ 0.063 & 0.086 $\pm$ 0.037 & $-$0.202 $\pm$ 0.016 \\
(26) &  & $10^5$ & \textbf{\boldmath 0.050 $\pm$ 0.046} & 0.238 $\pm$ 0.064 & 0.101 $\pm$ 0.043 & $-$0.136 $\pm$ 0.017 \\
 &  & $10^6$ & \textbf{\boldmath 0.062 $\pm$ 0.032} & 0.261 $\pm$ 0.081 & 0.110 $\pm$ 0.041 & $-$0.151 $\pm$ 0.020 \\
 &  & $10^7$ & \textbf{\boldmath 0.047 $\pm$ 0.028} & 0.272 $\pm$ 0.069 & 0.120 $\pm$ 0.049 & $-$0.152 $\pm$ 0.019 \\
 &  & cSCI & \textbf{\boldmath 0} & 0.272 $\pm$ 0.069 & 0.111 $\pm$ 0.047 & $-$0.161 $\pm$ 0.019 \\
\hline
 & 256 & $10^4$ & \textbf{\boldmath $-$0.026 $\pm$ 0.027} & 0.012 $\pm$ 0.025 & 0.010 $\pm$ 0.053 & $-$0.002 $\pm$ 0.013 \\
 &  & $10^5$ & $-$0.010 $\pm$ 0.010 & 0.007 $\pm$ 0.012 & \textbf{\boldmath $-$0.016 $\pm$ 0.032} & $-$0.023 $\pm$ 0.008 \\
 &  & $10^6$ & $-$0.005 $\pm$ 0.015 & 0.010 $\pm$ 0.015 & \textbf{\boldmath $-$0.016 $\pm$ 0.027} & $-$0.027 $\pm$ 0.007 \\
 &  & $10^7$ & $-$0.007 $\pm$ 0.010 & 0.007 $\pm$ 0.014 & \textbf{\boldmath $-$0.022 $\pm$ 0.009} & $-$0.030 $\pm$ 0.004 \\
 &  & cSCI & 0 & 0.007 $\pm$ 0.014 & \textbf{\boldmath $-$0.023 $\pm$ 0.012} & $-$0.031 $\pm$ 0.004 \\
\hline
\bisoxo{} & 128 & $10^4$ & \textbf{\boldmath 0.596 $\pm$ 0.673} & 3.355 $\pm$ 2.330 (9) & 3.949 $\pm$ 0.383 & 0.594 $\pm$ 0.781 \\
(32) &  & $10^5$ & \textbf{\boldmath $-$0.088 $\pm$ 0.207} & 3.800 $\pm$ 1.860 (9) & 4.164 $\pm$ 0.411 & 0.364 $\pm$ 0.627 \\
 &  & $10^6$ & \textbf{\boldmath 0.336 $\pm$ 0.203} & 4.666 $\pm$ 1.536 (9) & 4.271 $\pm$ 0.371 & $-$0.395 $\pm$ 0.519 \\
 &  & $10^7$ & \textbf{\boldmath 0.028 $\pm$ 0.019} & 3.447 $\pm$ 1.754 (13) & 4.120 $\pm$ 0.410 & 0.673 $\pm$ 0.495 \\
 &  & cSCI & \textbf{\boldmath 0} & 3.489 $\pm$ 1.467 (10) & 4.144 $\pm$ 0.419 & 0.655 $\pm$ 0.473 \\
\hline
 & 256 & $10^4$ & \textbf{\boldmath 0.286 $\pm$ 0.158} & --- & 1.414 $\pm$ 0.331 & --- \\
 &  & $10^5$ & \textbf{\boldmath 0.236 $\pm$ 0.161} & --- & 1.948 $\pm$ 0.649 & --- \\
 &  & $10^6$ & \textbf{\boldmath 0.131 $\pm$ 0.073} & --- & 1.791 $\pm$ 0.822 & --- \\
 &  & $10^7$ & \textbf{\boldmath 0.026 $\pm$ 0.037} & --- & 1.844 $\pm$ 0.895 & --- \\
 &  & cSCI & \textbf{\boldmath 0} & --- & 1.778 $\pm$ 0.757 & --- \\
\hline
 & 512 & $10^4$ & \textbf{\boldmath 0.462 $\pm$ 0.091} & --- & 0.723 $\pm$ 0.145 & --- \\
 &  & $10^5$ & \textbf{\boldmath 0.143 $\pm$ 0.061} & --- & 0.561 $\pm$ 0.088 & --- \\
 &  & $10^6$ & \textbf{\boldmath $-$0.004 $\pm$ 0.027} & --- & 0.621 $\pm$ 0.107 & --- \\
 &  & $10^7$ & \textbf{\boldmath $-$0.030 $\pm$ 0.025} & --- & 0.605 $\pm$ 0.111 & --- \\
 &  & cSCI & \textbf{\boldmath 0} & --- & 0.604 $\pm$ 0.129 & --- \\
\end{tabular}

\end{ruledtabular}
\end{table}

\begin{table}
\caption{Number of sweeps until DMRG convergence, $n_\mathrm{sweep}$, with the initial states constructed from the cSCI wave functions (plotted in Fig.~\ref{fig:convergence} of the main text).
The column for $\ket{\mathrm{randMPS}_D}$ shows the mean $\pm$ sample standard deviation over the runs that are not spin-contaminated ($\ev{\hat{S}^2} \leq 0.01$), and the number in parentheses is the number of such runs among the 20 seeds (omitted when it is 20).
The columns for $\ket{\mathrm{occ}_D}$ and $\ket{\Psi_D^{\eta=0.2}}$ show the difference between the mean over the uncontaminated runs and the mean for $\ket{\mathrm{randMPS}_D}$ $\pm$ its standard error.
When fewer than two runs are uncontaminated for either of the two initial states compared, the difference is not computed and is indicated by ---.
$^{\dagger}$ indicates that the difference exceeds three times its standard error.
For the condition marked with $^{\ddagger}$ (oxo-Mn(salen) with $D=512$), 55 of the 60 runs with the three initial states stopped at 12 sweeps, the lower limit of the stopping criterion used in this study, so $n_\mathrm{sweep}$ does not represent the speed of convergence in this case.
}
\label{tab:si_sweeps}
\begin{ruledtabular}
\begin{tabular}{lrccc}
System & $D$ & $\ket{\mathrm{randMPS}_D}$ & $\ket{\mathrm{occ}_D}$ (occ) & $\ket{\Psi_D^{\eta=0.2}}$ (prop.) \\
($N_O$) & & $n_\mathrm{sweep}$ & \multicolumn{2}{c}{$\bar{n}_\mathrm{sweep} - \bar{n}_\mathrm{sweep}^{\mathrm{randMPS}}$} \\
\hline
Perylene & 128 & 29.8 $\pm$ 5.8 (5) & $-$9.1 $\pm$ 2.9$^{\dagger}$ & $-$6.1 $\pm$ 2.7 \\
(20) & 256 & 32.1 $\pm$ 4.7 (15) & $-$6.7 $\pm$ 1.5$^{\dagger}$ & $-$4.3 $\pm$ 1.6 \\
 & 512 & 35.4 $\pm$ 5.6 (14) & $-$9.6 $\pm$ 1.9$^{\dagger}$ & $-$4.3 $\pm$ 2.1 \\
\hline
Pentacene & 128 & 24.2 $\pm$ 5.3 (10) & $-$5.8 $\pm$ 1.8$^{\dagger}$ & $-$4.8 $\pm$ 1.8 \\
(22) & 256 & 28.5 $\pm$ 6.7 (12) & $-$3.2 $\pm$ 2.1 & $-$4.8 $\pm$ 2.0 \\
 & 512 & 35.9 $\pm$ 7.6 (12) & $-$6.8 $\pm$ 2.3 & $-$4.5 $\pm$ 2.3 \\
\hline
Hexacene & 128 & 29.6 $\pm$ 3.0 (5) & $-$6.7 $\pm$ 1.8$^{\dagger}$ & $-$4.3 $\pm$ 1.5 \\
(26) & 256 & 40.0 $\pm$ 8.5 (2) & $-$7.4 $\pm$ 6.3 & $-$9.2 $\pm$ 6.2 \\
 & 512 & 44.5 $\pm$ 11.1 (6) & $-$8.2 $\pm$ 4.7 & $-$6.1 $\pm$ 4.6 \\
\hline
Heptacene & 128 & 43.2 $\pm$ 8.6 (8) & $-$17.1 $\pm$ 3.6$^{\dagger}$ & $-$13.7 $\pm$ 3.8$^{\dagger}$ \\
(30) & 256 & --- (0) & --- & --- \\
 & 512 & 53.0 $\pm$ 9.0 (3) & $-$18.0 $\pm$ 5.3$^{\dagger}$ & $-$13.8 $\pm$ 5.3 \\
\hline
Terrylene & 128 & 46.0 $\pm$ 12.3 (9) & $-$17.6 $\pm$ 4.3$^{\dagger}$ & $-$17.6 $\pm$ 4.4$^{\dagger}$ \\
(30) & 256 & 62.0 $\pm$ 26.8 (4) & $-$35.7 $\pm$ 13.5 & $-$31.9 $\pm$ 13.5 \\
 & 512 & 69.0 $\pm$ 17.5 (5) & $-$18.0 $\pm$ 8.0 & $-$33.5 $\pm$ 7.9$^{\dagger}$ \\
\hline
Ovalene & 128 & 31.8 $\pm$ 5.3 (6) & $-$12.4 $\pm$ 2.3$^{\dagger}$ & $-$10.2 $\pm$ 2.3$^{\dagger}$ \\
(32) & 256 & 40.0 $\pm$ 7.0 (3) & $-$2.8 $\pm$ 4.3 & $-$11.4 $\pm$ 4.1 \\
 & 512 & 50 (1) & --- & --- \\
\hline
Octacene & 128 & 61.9 $\pm$ 9.7 (7) & $-$30.7 $\pm$ 3.9$^{\dagger}$ & $-$29.0 $\pm$ 3.8$^{\dagger}$ \\
(34) & 256 & 52.1 $\pm$ 17.3 (7) & $-$19.3 $\pm$ 6.6 & $-$15.6 $\pm$ 6.6 \\
 & 512 & 59.2 $\pm$ 9.4 (4) & $-$9.9 $\pm$ 4.9 & $-$8.3 $\pm$ 4.9 \\
\hline\hline
oxo-Mn(salen) & 128 & 19.1 $\pm$ 3.6 & +2.9 $\pm$ 1.0 & +5.3 $\pm$ 1.4$^{\dagger}$ \\
(26) & 256 & 17.4 $\pm$ 3.0 & $-$3.8 $\pm$ 0.7$^{\dagger}$ & $-$4.2 $\pm$ 0.8$^{\dagger}$ \\
 & 512$^{\ddagger}$ & 12.5 $\pm$ 1.1 & $-$0.5 $\pm$ 0.2 & $-$0.5 $\pm$ 0.2 \\
\hline
Cr$_2$ & 128 & 46.9 $\pm$ 11.1 (16) & $-$5.1 $\pm$ 3.5 & $-$16.5 $\pm$ 3.1$^{\dagger}$ \\
(28) & 256 & 22.7 $\pm$ 4.4 & $-$3.9 $\pm$ 1.1$^{\dagger}$ & $-$0.3 $\pm$ 1.4 \\
 & 512 & 23.3 $\pm$ 3.1 & $-$1.2 $\pm$ 0.9 & $-$7.4 $\pm$ 0.8$^{\dagger}$ \\
\hline
\peroxo{} & 128 & 34.6 $\pm$ 7.9 (10) & $-$11.0 $\pm$ 2.7$^{\dagger}$ & $-$10.3 $\pm$ 2.6$^{\dagger}$ \\
(32) & 256 & 29.8 $\pm$ 5.6 (17) & $-$6.5 $\pm$ 1.5$^{\dagger}$ & $-$10.0 $\pm$ 1.5$^{\dagger}$ \\
 & 512 & 20.1 $\pm$ 4.9 & $-$3.4 $\pm$ 1.1$^{\dagger}$ & $-$5.3 $\pm$ 1.1$^{\dagger}$ \\
\hline
\bisoxo{} & 128 & --- (0) & --- & --- \\
(32) & 256 & 43.8 $\pm$ 6.1 (5) & --- & $-$8.1 $\pm$ 3.1 \\
 & 512 & --- (0) & --- & --- \\
\end{tabular}

\end{ruledtabular}
\end{table}

\clearpage
\section{Dependence on the mixing parameter $\eta$}
\label{sec:si_eta}
In the numerical calculations in the main text, the mixing parameter of the proposed state $\ket{\Psi_D^{\eta}}$ [Eq.~\eqref{eq: proposed state in compressed form} of the main text] was set to $\eta=0.2$.
In this section, we show how the DMRG results change with $\eta$ and discuss an appropriate choice of $\eta$.

We used six values, $\eta=0.05$, 0.1, 0.3, 0.5, 0.8, and 0.9, and all the other settings were the same as those in the main text.
The systems were perylene ($D=128$ and 256), pentacene ($D=128$ and 256), hexacene ($D=256$), heptacene ($D=512$), \ce{Cr2}, \peroxo, and \bisoxo (the last three with $D=128$, 256, and 512).
For each condition, we performed DMRG calculations with 20 random seeds using $\ket{\Psi_D^{\eta}}$ as the initial state.
Spin contamination ($\ev{\hat{S}^2} > 0.01$) occurred only for $\eta=0.05$ (1 of 20 runs for perylene with $D=128$ and 2 of 20 runs for pentacene with $D=128$) and not for the other values of $\eta$.
This suggests that $\eta$ as small as 0.1 is sufficient to prevent spin contamination.

\begin{figure}[H]
\centering
\includegraphics{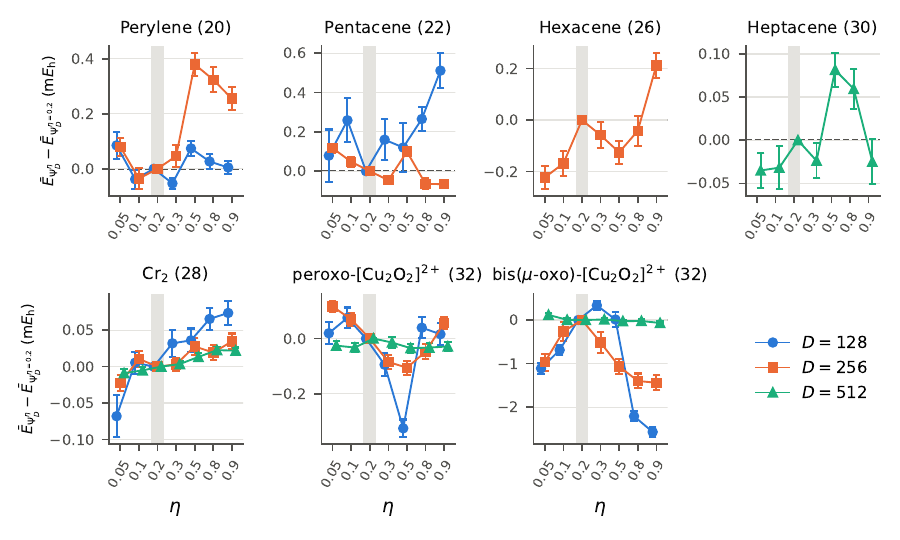}%
\caption{Change in the final DMRG energies with $\ket{\Psi_D^{\eta}}$ as the initial state when the mixing parameter $\eta$ is varied. The vertical axis is the difference of the means from those with $\eta=0.2$, $\bar{E}_{\Psi_D^{\eta}} - \bar{E}_{\Psi_D^{\eta=0.2}}$ (m$E_\mathrm{h}$), and the error bars show the standard errors. The values of $\eta$ are placed at equal intervals on the horizontal axis, which is therefore not proportional to $\eta$.
The value at $\eta=0.2$, indicated by the gray band, is 0 because it is the reference.
The points for the same $\eta$ are shifted horizontally for different $D$ to avoid overlap.}
\label{fig:si_eta_scan}
\end{figure}

Figure~\ref{fig:si_eta_scan} and Table~\ref{tab:si_eta_scan} show the differences in the mean DMRG energies from those with $\eta=0.2$.
For the PAHs, the energy was lower than that with $\eta=0.2$ with statistical significance only for hexacene with $D=256$ and $\eta=0.05$ and 0.1 and for pentacene with $D=256$ and $\eta=0.9$.
For the transition-metal complexes, the energies for \ce{Cr2} and \peroxo differed from those with $\eta=0.2$ by at most about 0.1 m$E_\mathrm{h}$ in most cases.
The exceptions were \peroxo with $\eta=0.5$ and $D=128$ and 256, for which significant decreases of 0.33 and 0.11 m$E_\mathrm{h}$, respectively, were found.
For \bisoxo, on the other hand, there were values of $\eta$ that lowered the energy by more than 1 m$E_\mathrm{h}$ for $D=128$ and 256, but there was no such case for $D=512$.

From these results, we consider $\eta=0.2$ to be a reasonable parameter that avoids spin contamination while securing a certain degree of energy lowering, although it is not necessarily the best choice for each system.
Validation for other systems remains for future work.

\begin{table}
\caption{Change in the final DMRG energies (m$E_\mathrm{h}$) with $\ket{\Psi_D^{\eta}}$ as the initial state when the mixing parameter $\eta$ is varied.
Each cell shows the difference of the mean from that with $\eta=0.2$, $\bar{E}_{\Psi_D^{\eta}} - \bar{E}_{\Psi_D^{\eta=0.2}}$, $\pm$ its standard error.
The conditions other than $\eta$ are the same as those in the main text, with 20 seeds for each condition. The spin-contaminated runs were excluded from the means (for $\eta=0.05$, 1 run for perylene with $D=128$ and 2 runs for pentacene with $D=128$).
$^{\dagger}$ indicates that the difference exceeds three times its standard error.}
\label{tab:si_eta_scan}
\begin{ruledtabular}
\begin{tabular}{lcccccc}
Molecule ($N_O$) & \multicolumn{6}{c}{$\eta$} \\
\quad $D$ & 0.05 & 0.1 & 0.3 & 0.5 & 0.8 & 0.9 \\
\hline
\multicolumn{7}{l}{Perylene (20)} \\
\quad 128 & 0.085 $\pm$ 0.048 & $-$0.038 $\pm$ 0.034 & $-$0.053 $\pm$ 0.019 & 0.074 $\pm$ 0.028 & 0.027 $\pm$ 0.026 & 0.005 $\pm$ 0.023 \\
\quad 256 & 0.080 $\pm$ 0.032 & $-$0.036 $\pm$ 0.039 & 0.046 $\pm$ 0.039 & 0.380 $\pm$ 0.041$^{\dagger}$ & 0.324 $\pm$ 0.045$^{\dagger}$ & 0.255 $\pm$ 0.042$^{\dagger}$ \\
\hline
\multicolumn{7}{l}{Pentacene (22)} \\
\quad 128 & 0.079 $\pm$ 0.132 & 0.259 $\pm$ 0.112 & 0.160 $\pm$ 0.105 & 0.120 $\pm$ 0.123 & 0.265 $\pm$ 0.059$^{\dagger}$ & 0.511 $\pm$ 0.089$^{\dagger}$ \\
\quad 256 & 0.117 $\pm$ 0.023$^{\dagger}$ & 0.048 $\pm$ 0.025 & $-$0.046 $\pm$ 0.021 & 0.099 $\pm$ 0.022$^{\dagger}$ & $-$0.065 $\pm$ 0.027 & $-$0.066 $\pm$ 0.018$^{\dagger}$ \\
\hline
\multicolumn{7}{l}{Hexacene (26)} \\
\quad 256 & $-$0.223 $\pm$ 0.046$^{\dagger}$ & $-$0.168 $\pm$ 0.048$^{\dagger}$ & $-$0.059 $\pm$ 0.049 & $-$0.125 $\pm$ 0.045 & $-$0.042 $\pm$ 0.058 & 0.212 $\pm$ 0.048$^{\dagger}$ \\
\hline
\multicolumn{7}{l}{Heptacene (30)} \\
\quad 512 & $-$0.035 $\pm$ 0.020 & $-$0.032 $\pm$ 0.025 & $-$0.024 $\pm$ 0.020 & 0.081 $\pm$ 0.020$^{\dagger}$ & 0.059 $\pm$ 0.023 & $-$0.025 $\pm$ 0.026 \\
\hline
\multicolumn{7}{l}{Cr$_2$ (28)} \\
\quad 128 & $-$0.068 $\pm$ 0.029 & 0.005 $\pm$ 0.015 & 0.032 $\pm$ 0.019 & 0.036 $\pm$ 0.016 & 0.065 $\pm$ 0.015$^{\dagger}$ & 0.074 $\pm$ 0.017$^{\dagger}$ \\
\quad 256 & $-$0.023 $\pm$ 0.011 & 0.011 $\pm$ 0.011 & 0.003 $\pm$ 0.009 & 0.028 $\pm$ 0.011 & 0.019 $\pm$ 0.010 & 0.035 $\pm$ 0.011$^{\dagger}$ \\
\quad 512 & $-$0.009 $\pm$ 0.005 & $-$0.005 $\pm$ 0.005 & 0.004 $\pm$ 0.005 & 0.013 $\pm$ 0.005 & 0.023 $\pm$ 0.005$^{\dagger}$ & 0.022 $\pm$ 0.004$^{\dagger}$ \\
\hline
\multicolumn{7}{l}{\peroxo{} (32)} \\
\quad 128 & 0.019 $\pm$ 0.040 & 0.075 $\pm$ 0.037 & $-$0.095 $\pm$ 0.041 & $-$0.325 $\pm$ 0.032$^{\dagger}$ & 0.039 $\pm$ 0.038 & 0.016 $\pm$ 0.040 \\
\quad 256 & 0.116 $\pm$ 0.020$^{\dagger}$ & 0.069 $\pm$ 0.024 & $-$0.085 $\pm$ 0.026$^{\dagger}$ & $-$0.106 $\pm$ 0.026$^{\dagger}$ & $-$0.048 $\pm$ 0.027 & 0.056 $\pm$ 0.022 \\
\quad 512 & $-$0.026 $\pm$ 0.016 & $-$0.033 $\pm$ 0.018 & $-$0.014 $\pm$ 0.020 & $-$0.035 $\pm$ 0.016 & $-$0.033 $\pm$ 0.016 & $-$0.029 $\pm$ 0.016 \\
\hline
\multicolumn{7}{l}{\bisoxo{} (32)} \\
\quad 128 & $-$1.109 $\pm$ 0.122$^{\dagger}$ & $-$0.688 $\pm$ 0.113$^{\dagger}$ & 0.334 $\pm$ 0.104$^{\dagger}$ & 0.011 $\pm$ 0.175 & $-$2.205 $\pm$ 0.113$^{\dagger}$ & $-$2.565 $\pm$ 0.118$^{\dagger}$ \\
\quad 256 & $-$0.967 $\pm$ 0.193$^{\dagger}$ & $-$0.262 $\pm$ 0.224 & $-$0.515 $\pm$ 0.250 & $-$1.065 $\pm$ 0.181$^{\dagger}$ & $-$1.397 $\pm$ 0.172$^{\dagger}$ & $-$1.438 $\pm$ 0.171$^{\dagger}$ \\
\quad 512 & 0.117 $\pm$ 0.034$^{\dagger}$ & 0.004 $\pm$ 0.040 & 0.013 $\pm$ 0.037 & $-$0.026 $\pm$ 0.036 & $-$0.023 $\pm$ 0.035 & $-$0.069 $\pm$ 0.034 \\
\end{tabular}

\end{ruledtabular}
\end{table}

\section{Larger noise and bond-dimension ramp}
\label{sec:si_noise_ramp}
In the calculations in the main text, the noise in DMRG (the \texttt{noise} parameter of \blk) was set to $10^{-4}$ in the first four sweeps, $10^{-5}$ in the fifth to eighth sweeps, and 0 thereafter, and the bond dimension $D$ was kept constant in all the sweeps.
In this section, we examine two common techniques to avoid local minima in DMRG, which may cause spin contamination: a method that uses larger noise and a method that increases the bond dimension step by step (hereafter called the $D$ ramp).
The target systems are perylene, hexacene, and heptacene among the PAHs, and we performed DMRG calculations started from $\ket{\mathrm{randMPS}_D}$ with 20 random seeds for each of $D=128$, 256, and 512.
A run was judged to be spin-contaminated when its final state had $\ev{\hat{S}^2} > 0.01$, i.e., was not the target singlet state.
In the two methods, only the following points were changed from the calculations in the main text.
\begin{itemize}
\item In the method with larger noise, the noise was set to $10^{-3}$ in the first four sweeps, $10^{-4}$ in the fifth to eighth sweeps, and 0 thereafter. In other words, it was ten times larger than in the main text.
\item In the $D$ ramp, the bond dimension was set to $D/4$ in the first four sweeps, $D/2$ in the fifth and sixth sweeps, and $D$ thereafter. The initial random MPS was generated with bond dimension $D/4$. The strength of the noise was the same as in the main text.
\end{itemize}

Table~\ref{tab:si_noise_ramp} shows the numbers of spin-contaminated runs.
With ten times larger noise, the number of contaminated runs for perylene decreased from 26 to 6 out of 60 runs (20 runs for each of the three values of $D$), and it became 0 for $D=512$.
In contrast, for hexacene (from 47 to 48) and heptacene (from 49 to 47), the number of contaminated runs hardly changed.
With the $D$ ramp, the number of contaminated runs out of the 180 runs for the three molecules and three values of $D$ decreased from 122 to 108.
Thus, neither method completely prevented spin contamination.
This is in contrast to the proposed initial state $\ket{\Psi_D^{\eta}}$ with $\eta=0.2$, which caused no spin contamination in any of the calculations in Secs.~\ref{sec:results_pahs} and \ref{sec:results_tms} of the main text.

\begin{table}[H]
\caption{Numbers of spin-contaminated runs (out of 20 seeds) in DMRG with $\ket{\mathrm{randMPS}_D}$ as the initial state. Default denotes the same conditions as in the main text, and its runs are the same as those in Table~\ref{tab:contamination} of the main text. Noise $\times 10$ denotes the conditions with ten times larger \texttt{noise}, and $D$ ramp denotes the method that increases the bond dimension $D$ step by step (see the text for details).}
\label{tab:si_noise_ramp}
\begin{ruledtabular}
\begin{tabular}{lccccccccc}
Molecule ($N_O$) & \multicolumn{3}{c}{Perylene (20)} & \multicolumn{3}{c}{Hexacene (26)} & \multicolumn{3}{c}{Heptacene (30)} \\
\cline{2-4} \cline{5-7} \cline{8-10}
$D$ & 128 & 256 & 512 & 128 & 256 & 512 & 128 & 256 & 512 \\
\hline
Default & 15 & 5 & 6 & 15 & 18 & 14 & 12 & 20 & 17 \\
Noise $\times 10$ & 5 & 1 & 0 & 16 & 18 & 14 & 11 & 20 & 16 \\
$D$ ramp & 5 & 7 & 13 & 16 & 16 & 15 & 9 & 14 & 13 \\
\end{tabular}

\end{ruledtabular}
\end{table}

\section{Boys-localized orbitals}
\label{sec:si_orbital_localization}
In the calculations in the main text, we used the RHF orbitals (except for oxo-Mn(salen)) or the orbitals selected and constructed by AVAS (for oxo-Mn(salen)) as the active orbitals, which we refer to as \textit{canonical orbitals} in this section.
Since the choice of molecular orbitals is known to be important in DMRG calculations~\cite{Wouters2014review,Olivares2015practice,Ma2013natorb}, in this section we show how the DMRG results change when the orbitals are Boys-localized within the same active space (hereafter, Boys orbitals)~\cite{Foster1960boys}.

The target systems are perylene, hexacene, and heptacene among the PAHs and oxo-Mn(salen), \peroxo, and \bisoxo among the transition-metal complexes.
For these systems, we constructed the Boys orbitals by Boys-localizing the occupied and unoccupied orbitals of the active space used in the main text separately.
Since the occupied and unoccupied orbitals are not mixed, the RHF determinant is the same as that with the canonical orbitals.
In addition, since the active space itself is the same, the full configuration interaction (FCI) limit is the same, and the difference between the two sets of orbitals appears only in DMRG with a finite bond dimension $D$.
The cSCI wave functions were constructed by HBCI as for the canonical orbitals, and all the other DMRG conditions, including the four initial states, were also the same.

First, Table~\ref{tab:si_boys_contamination} compares the numbers of spin-contaminated runs (those with $\ev{\hat{S}^2} > 0.01$ for the final state) between the two sets of orbitals.
The spin contamination with the random MPS as the initial state, which was observed for the PAHs and \peroxo, was completely eliminated by using the Boys orbitals.
For \bisoxo, on the other hand, the contamination with the occupation-informed random MPS $\ket{\mathrm{occ}_D}$ was eliminated, but spin contamination was still observed with the random MPS as the initial state.

Next, we examined the DMRG energies of the PAHs with the Boys orbitals.
For all the molecules and values of $D$, the differences among the mean energies obtained with the four initial states (the random MPS, the occupation-informed random MPS, the proposed state, and the compressed cSCI wave function) were extremely small, at most $2\times10^{-5}\,E_\mathrm{h}$, and practically negligible.
This means that, for the PAHs, the use of the Boys orbitals almost eliminated the dependence of the energy on the initial state and made the convergence of DMRG extremely good.
Moreover, as shown in Table~\ref{tab:si_boys_pah_best}, comparing the lowest mean energies obtained with the two sets of orbitals, the Boys orbitals gave energies lower than the canonical orbitals by as much as 40--209 m$E_\mathrm{h}$ for the same $D$.
This also indicates that the Boys orbitals are more advantageous for the DMRG calculations of the PAHs examined here.

For the transition-metal complexes, however, the results still depended on the initial state, in particular for \bisoxo, as with the canonical orbitals analyzed in the main text.
Table~\ref{tab:si_boys_tms} shows the results with the Boys orbitals in the same form as Table~\ref{tab:results_csci}.
For oxo-Mn(salen) and \peroxo, the energy differences among the initial states became much smaller with the Boys orbitals than with the canonical orbitals.
For \bisoxo, on the other hand, the differences among the initial states remained.
With the canonical orbitals for \bisoxo, the lowest energy was obtained with the SCI wave function compressed to bond dimension $D$, $\ket{\psi_\mathrm{cSCI}^D}$, whereas with the Boys orbitals, the proposed initial state gave the lowest mean energy with statistical significance for all $D$.
We note that the mean energies themselves were lower with the Boys orbitals than with the canonical orbitals for all the initial states, as shown in Table~\ref{tab:si_boys_tm_difference}.

From these results, although the usefulness of the initial state proposed in this study depends on the orbitals, there exists at least one case (\bisoxo) in which it is useful with both types of orbitals examined here: it avoided the spin contamination that occurred with $\ket{\mathrm{occ}_D}$ for the canonical orbitals, and it gave the lowest energy for the Boys orbitals.

\begin{table}
\caption{Numbers of spin-contaminated DMRG runs ($\ev{\hat{S}^2} > 0.01$) out of 20 seeds, shown in the form canonical orbitals $\to$ Boys orbitals. For the combinations of (molecule, initial state, $D$) not listed in the table, no contamination occurred with either set of orbitals.}
\label{tab:si_boys_contamination}
\begin{ruledtabular}
\begin{tabular}{llccc}
Molecule ($N_O$) & Initial state & \multicolumn{3}{c}{Canonical $\to$ Boys} \\
\cline{3-5}
 & & $D=128$ & $D=256$ & $D=512$ \\
\hline
Perylene (20) & $\ket{\mathrm{randMPS}_D}$ & 15 $\to$ 0 & 5 $\to$ 0 & 6 $\to$ 0 \\
Hexacene (26) & $\ket{\mathrm{randMPS}_D}$ & 15 $\to$ 0 & 18 $\to$ 0 & 14 $\to$ 0 \\
Heptacene (30) & $\ket{\mathrm{randMPS}_D}$ & 12 $\to$ 0 & 20 $\to$ 0 & 17 $\to$ 0 \\
\hline
\peroxo{} (32) & $\ket{\mathrm{randMPS}_D}$ & 10 $\to$ 0 & 3 $\to$ 0 & 0 $\to$ 0 \\
\bisoxo{} (32) & $\ket{\mathrm{randMPS}_D}$ & 20 $\to$ 20 & 15 $\to$ 16 & 20 $\to$ 1 \\
 & $\ket{\mathrm{occ}_D}$ & 10 $\to$ 0 & 20 $\to$ 0 & 20 $\to$ 0 \\
\end{tabular}

\end{ruledtabular}
\end{table}

\begin{table}
\caption{Comparison of the DMRG energies of the PAHs with the canonical and Boys orbitals. For each set of orbitals, the lowest of the mean DMRG energies with $\ket{\psi_\mathrm{cSCI}^D}$ (SCI), $\ket{\mathrm{occ}_D}$ (occ), and $\ket{\Psi_D^{\eta=0.2}}$ (prop.) as the initial states, $\bar{E}_\mathrm{best}$, is shown; for the canonical orbitals, the initial state that gave it is also shown (the same as the bold values in Table~\ref{tab:results_csci}). The rightmost column shows their difference. For the Boys orbitals, the initial state is not shown because the differences among the means for the initial states are at most $2\times10^{-5}\,E_\mathrm{h}$.}
\label{tab:si_boys_pah_best}
\begin{ruledtabular}
\begin{tabular}{lrcccc}
Molecule & $D$ & \multicolumn{2}{c}{Canonical} & Boys & $\bar{E}_\mathrm{best}^\mathrm{Boys} - \bar{E}_\mathrm{best}^\mathrm{can}$ \\
\cline{3-4} \cline{5-5}
($N_O$) & & $\bar{E}_\mathrm{best}$ ($E_\mathrm{h}$) & Initial state & $\bar{E}_\mathrm{best}$ ($E_\mathrm{h}$) & (m$E_\mathrm{h}$) \\
\hline
Perylene & 128 & $-$755.362463 & prop. & $-$755.438568 & $-$76.105 \\
(20) & 256 & $-$755.381999 & prop. & $-$755.442743 & $-$60.744 \\
 & 512 & $-$755.404191 & prop. & $-$755.444300 & $-$40.109 \\
\hline
Hexacene & 128 & $-$982.106593 & occ & $-$982.265246 & $-$158.653 \\
(26) & 256 & $-$982.134364 & prop. & $-$982.267946 & $-$133.581 \\
 & 512 & $-$982.164318 & SCI & $-$982.268602 & $-$104.285 \\
\hline
Heptacene & 128 & $-$1132.906891 & occ & $-$1133.116342 & $-$209.451 \\
(30) & 256 & $-$1132.934540 & prop. & $-$1133.120530 & $-$185.990 \\
 & 512 & $-$1132.969400 & prop. & $-$1133.121734 & $-$152.334 \\
\end{tabular}

\end{ruledtabular}
\end{table}

\begin{table}
\caption{Final DMRG energies (m$E_\mathrm{h}$) of the transition-metal complexes with the Boys orbitals. The rules for the columns, bold values, $^{\dagger}$, and the Order column are the same as in Table~\ref{tab:results_csci}. Since the values are given to three decimal places, values and standard deviations smaller than 0.0005 m$E_\mathrm{h}$ are shown as 0.000 (the significance $^{\dagger}$ and the bold values for the lowest means were determined from the unrounded values).}
\label{tab:si_boys_tms}
\begin{ruledtabular}
\begin{tabular}{lrccccc}
Complex & $D$ & $\ket{\psi_\mathrm{cSCI}^D}$ (SCI) & $\ket{\mathrm{occ}_D}$ (occ) & $\ket{\Psi_D^{\eta=0.2}}$ (prop.) & $\Delta$ & Order \\
($N_O$) & & $E - E_\mathrm{cSCI}$ & $E - E_{\psi_\mathrm{cSCI}^D}$ & $E - E_{\psi_\mathrm{cSCI}^D}$ & $\bar{E}_{\Psi_D^{\eta=0.2}} - \bar{E}_{\mathrm{occ}_D}$ & (low $\to$ high) \\
\hline
oxo-Mn(salen) & 128 & $-$35.513 & $-$0.013 $\pm$ 0.011$^{\dagger}$ & \textbf{\boldmath $-$0.049 $\pm$ 0.009}$^{\dagger}$ & $-$0.036 $\pm$ 0.003$^{\dagger}$ & prop. $<$ occ $<$ SCI \\
(26) & 256 & $-$38.306 & 0.002 $\pm$ 0.002$^{\dagger}$ & \textbf{\boldmath $-$0.002 $\pm$ 0.001}$^{\dagger}$ & $-$0.004 $\pm$ 0.000$^{\dagger}$ & prop. $<$ SCI $<$ occ \\
 & 512 & \textbf{\boldmath $-$39.299} & 0.002 $\pm$ 0.000$^{\dagger}$ & 0.001 $\pm$ 0.000$^{\dagger}$ & $-$0.001 $\pm$ 0.000$^{\dagger}$ & SCI $<$ prop. $<$ occ \\
\hline
\peroxo{} & 128 & \textbf{\boldmath $-$28.905} & 0.067 $\pm$ 0.174 & 0.024 $\pm$ 0.097 & $-$0.043 $\pm$ 0.045 & --- \\
(32) & 256 & \textbf{\boldmath $-$35.924} & 0.007 $\pm$ 0.025 & 0.004 $\pm$ 0.018 & $-$0.003 $\pm$ 0.007 & --- \\
 & 512 & \textbf{\boldmath $-$38.854} & 0.011 $\pm$ 0.003$^{\dagger}$ & 0.007 $\pm$ 0.004$^{\dagger}$ & $-$0.004 $\pm$ 0.001$^{\dagger}$ & SCI $<$ prop. $<$ occ \\
\hline
\bisoxo{} & 128 & $-$42.880 & 0.101 $\pm$ 0.343 & \textbf{\boldmath $-$1.125 $\pm$ 0.130}$^{\dagger}$ & $-$1.227 $\pm$ 0.082$^{\dagger}$ & prop. $<$ SCI $\sim$ occ \\
(32) & 256 & $-$59.875 & $-$0.058 $\pm$ 0.177 & \textbf{\boldmath $-$0.405 $\pm$ 0.062}$^{\dagger}$ & $-$0.347 $\pm$ 0.042$^{\dagger}$ & prop. $<$ occ $\sim$ SCI \\
 & 512 & $-$71.220 & 0.092 $\pm$ 0.021$^{\dagger}$ & \textbf{\boldmath $-$0.218 $\pm$ 0.015}$^{\dagger}$ & $-$0.309 $\pm$ 0.006$^{\dagger}$ & prop. $<$ SCI $<$ occ \\
\end{tabular}

\end{ruledtabular}
\end{table}

\begin{table}
\caption{Differences between the mean DMRG energies of the transition-metal complexes with the Boys and canonical orbitals, $\bar{E}^\mathrm{Boys} - \bar{E}^\mathrm{can}$ (m$E_\mathrm{h}$), $\pm$ their standard errors.
For $\ket{\psi_\mathrm{cSCI}^D}$, only the differences are shown because there is a single run for each set of orbitals.
For $\ket{\mrm{occ}_D}$ of \bisoxo with the canonical orbitals and $D=128$, 10 runs were contaminated, so the mean and error were computed from the remaining 10 runs.
--- indicates the conditions in which all 20 runs with the canonical orbitals were contaminated.}
\label{tab:si_boys_tm_difference}
\begin{ruledtabular}
\begin{tabular}{lrccc}
Complex & $D$ & $\ket{\psi_\mathrm{cSCI}^D}$ (SCI) & $\ket{\mathrm{occ}_D}$ (occ) & $\ket{\Psi_D^{\eta=0.2}}$ (prop.) \\
($N_O$) & & \multicolumn{3}{c}{$\bar{E}^\mathrm{Boys} - \bar{E}^\mathrm{can}$} \\
\hline
oxo-Mn(salen) & 128 & $-$15.149 & $-$15.435 $\pm$ 0.016 & $-$15.310 $\pm$ 0.011 \\
(26) & 256 & $-$8.143 & $-$8.148 $\pm$ 0.003 & $-$8.122 $\pm$ 0.003 \\
 & 512 & $-$3.969 & $-$3.976 $\pm$ 0.001 & $-$3.967 $\pm$ 0.000 \\
\hline
\peroxo{} & 128 & $-$1.333 & $-$1.487 $\pm$ 0.042 & $-$1.999 $\pm$ 0.037 \\
(32) & 256 & $-$2.341 & $-$2.109 $\pm$ 0.009 & $-$2.261 $\pm$ 0.019 \\
 & 512 & $-$1.332 & $-$1.288 $\pm$ 0.002 & $-$1.274 $\pm$ 0.016 \\
\hline
\bisoxo{} & 128 & $-$0.262 & $-$3.650 $\pm$ 0.470 (10) & $-$5.532 $\pm$ 0.098 \\
(32) & 256 & $-$0.690 & --- & $-$2.873 $\pm$ 0.170 \\
 & 512 & $-$0.848 & --- & $-$1.669 $\pm$ 0.029 \\
\end{tabular}

\end{ruledtabular}
\end{table}

\end{document}